\documentclass[aps,prl,reprint,superscriptaddress,longbibliography,floatfix]{revtex4-2}
\usepackage{amsmath,amssymb,graphicx,microtype}
\usepackage{xcolor}
\definecolor{linkink}{HTML}{154C8B}
\usepackage[colorlinks=true,linkcolor=linkink,citecolor=linkink,urlcolor=linkink]{hyperref}
\hypersetup{pdftitle={Shared Quantum Handedness from Unentangled Signals}}
\newcommand{\tr}{\operatorname{Tr}}
\newcommand{\ii}{\mathrm{i}}
\newcommand{\T}{^{\mathsf T}}
\newcommand{\ket}[1]{\lvert #1\rangle}
\newcommand{\norm}[1]{\lVert #1\rVert}
\newcommand{\F}[1]{\norm{#1}_{\mathrm F}}
\newcommand{\W}{\mathsf W}
\newcommand{\Real}{\operatorname{Re}}
\newcommand{\Imag}{\operatorname{Im}}
\newcommand{\HH}{\mathcal H}
\newcommand{\TT}{\mathcal T}
\newcommand{\EE}{\mathbb E}

\newtheorem{theorem}{Theorem}
\newtheorem{lemma}{Lemma}
\begin{document}

\title{Shared Quantum Handedness from Unentangled Signals}

\author{Xu Chen}
\email{cnc@hebust.edu.cn}
\affiliation{School of Sciences, Hebei University of Science and Technology, Shijiazhuang 050018, Hebei, People's Republic of China}

\author{Xue Ma}
\affiliation{Network Management Center,
China Mobile Communications Group Hebei Co., Ltd., Shijiazhuang 050000, Hebei, People's Republic of China}
\begin{abstract}
Pairwise comparisons of unentangled signals can certify a common
Pauli handedness among three independent sources up to global
conjugation. Averaging over the input sign hides the axis.
With two perfect comparisons, real quantum theory limits
success on the third to $2/3$. Above this limit, the certified
cost of recovering each source's states from their transposes
jumps from 0 to $1/3$ in mean trace distance. With noise,
the jump in the common bound equals the error imbalance at
the exact real quantum boundary. It can occur as one measurement
varies smoothly with fixed sources.
\end{abstract}
\maketitle

The ordered product $X(hY)Z=\ii h I$ encodes the
handedness $h=\pm1$ of a Pauli frame. Global complex
conjugation reverses every frame while preserving all
measurement probabilities. This ambiguity persists in
self-testing~\cite{navascues2023,sarkar2026}. Bell tests
can align several Pauli frames up to a single global
conjugation~\cite{bowles2018,bhaumik2026}. Can independent
sources be certified to agree on an orientation whose
absolute sign is unobservable?

\begin{figure*}[t]
\centering
\includegraphics[width=\textwidth]{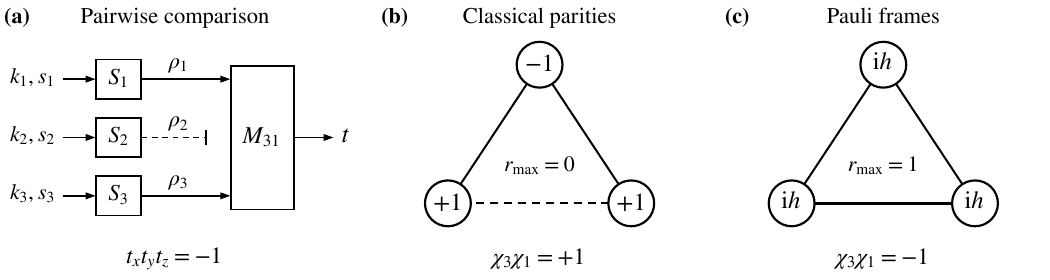}
\caption{Closing a perfect path.
(a) The sources $S_j$ independently send states $\rho_j(k_j,s_j)$.
The receiver selects a pair (here $31$), discards the unused
signal, and reports the outcome $t$ before learning the inputs.
Perfect comparisons on $12$ and $23$ imply $\chi_1=\chi_3=\chi$.
(b) Alternating parities give $\chi^2=+1$, limiting success
on $31$ to $2/3$. (c) Either shared Pauli handedness $h=\pm1$
gives $\chi^2=(\ii h)^2=-1$ and allows perfect closure.}
\label{fig:triangle}
\end{figure*}

Complex amplitudes shape the geometry of state
ensembles~\cite{fernandes2024,elliott2025} and the
correlations in networks that distribute entangled
pairs~\cite{renou2021real,li2022real,wu2022real,bednorz2022,
yao2024,batle2025,weilenmann2025real}. Here, we consider three independent sources sending unentangled signals to a single receiver, who compares one pair at a time [Fig.~\ref{fig:triangle}(a)]. For any input triple, the sources prepare a tensor product of three finite-dimensional states, each determined by its own input. Both this composition rule and source independence are essential in tests of real quantum theory ~\cite{barrios2026,
hoffreumon2026a,hoffreumon2026b}.

Each source encodes a sign along one of three axes.
Averaging over the sign hides the axis. For each possible
common axis, the receiver predicts the product of the two
signs. The three predictions must have odd parity.

For Pauli frames $j$ and $l$, the three products of corresponding
observables commute and multiply to $-h_jh_l I$. Their
joint outcomes have odd parity precisely when the frames
agree in handedness. Classical sources can reproduce the
ideal statistics on any two pairs by assigning opposite
parities across each pair. These parities cannot alternate
around a triangle.

Let $Q$ be one minus the sum of the three mismatch
probabilities. The classical, real quantum, and complex
quantum maxima of $Q$ are $2/3$, $\sqrt{2/3}$, and $1$,
respectively. Two experiments with the same $Q$ can lie on
opposite sides of the real quantum boundary. Let $b$ be
the mismatch probability on the third pair minus the sum
on the first two. From two perfect comparisons to the
real maximum of $Q$, the boundary traces an arc of the
ellipse \mbox{$Q^2+2b^2=2/3$} (Theorem~\ref{thm:global}).

Above the arc, all three sources in any given realization
favor the same Pauli handedness under optimal decoding.
To see what this implies for one source, we ask how well
a single quantum channel can recover its six states from
their transposes~\cite{buscemi2003}.
As the third comparison improves at fixed total error
on the first two, the sharp common lower bound on the
mean recovery error jumps from zero to the value of $b$
at the crossing (Theorem~\ref{thm:jump}). Even with all three sources fixed, smoothly varying a single measurement can trigger this jump.

\textit{The triangle protocol.}---%
Source $j$ receives an axis $k\in\{x,y,z\}$ and a sign
$s=\pm1$. It sends a state in an arbitrary finite dimension,
\begin{equation}
 \rho_j(k,s)=\omega_j+s\Delta_{jk},
 \label{eq:erase}
\end{equation}
where $2\Delta_{jk}=\rho_j(k,+)-\rho_j(k,-)$.
All three binary ensembles have the same average state
$\omega_j$, as in steering~\cite{hjw1993}. This equality
on the full transmitted system, including any classical flags,
hides the axis.
Such constraints allow certification without a dimension
bound~\cite{spekkens2005,tavakoli2018,singh2025,pandey2026}.
Conditioned on the inputs, the joint state is
$\bigotimes_{j=1}^3\rho_j(k_j,s_j)$. Each source may use
private randomness. The devices share no prior randomness
or quantum systems.

Upon receiving the signals, the receiver selects a pair $e=jl$
independently of the inputs and measures only that pair
with a fixed four-outcome positive operator-valued
measure (POVM) $\{M_e(t)\}$. Before learning the inputs,
the receiver reports the outcome $t$, one of the four
sign triples in $\{\pm1\}^3$ with $t_xt_yt_z=-1$.

For ideal states $(I+sP_k(h))/2$ with \mbox{$P(h)=(X,hY,Z)$},
the Bell basis jointly diagonalizes the three commuting
observables $P_k(h)\otimes P_k(h)$~\cite{mermin1990parity}.
A Bell measurement gives
\begin{equation}
 P(t\mid jl,k,s,k',s')=\tfrac14\big(1+\delta_{kk'}ss't_k\big).
 \label{eq:table}
\end{equation}
Axis hiding is a preparation assumption. If classical
sources could send $(k,s)$, the receiver could sample
Eq.~\eqref{eq:table} directly.

In scored trials the three sources receive a common
uniformly random axis $k$ and independent uniform signs.
The prediction $t_k$ for $s_js_l$ has mismatch probability
$p_e$. The first moment $T_e(k)=\sum_t t_k M_e(t)$ gives
the correlation $C_e(k)=\tr[T_e(k)(\Delta_{jk}\otimes\Delta_{lk})]$.
Averaging over axes gives the visibility
$\nu_e=\EE_k C_e(k)=1-2p_e$. We use the edge error and score
\begin{equation}
 E_e=3p_e=\tfrac32(1-\nu_e),\qquad Q_e=1-E_e.
 \label{eq:score}
\end{equation}
Write $A=E_{12}+E_{23}$ for the total path error and
$r=Q_{31}$ for the closing score. We focus on $0\le r\le1$,
corresponding to a closing success probability $(2+r)/3\ge2/3$.
The mean score $Q=\tfrac13\sum_e Q_e$ and the imbalance
$b=p_{31}-p_{12}-p_{23}$ separate the path comparisons
from the closing comparison,
\[
 Q+b=1-\tfrac23 A,\qquad Q-b=\nu_{31}=\tfrac{1+2r}{3}.
\]

\begin{lemma}[Classical bounds]\label{lem:cl}
On any two edges, classical sources satisfying
Eq.~\eqref{eq:erase} can reproduce the ideal conditional
distribution~\eqref{eq:table} for all inputs.
On the full triangle, the classical bound $Q\le 2/3$ is tight.
\end{lemma}

Opposite parities suffice along a path but cannot
alternate around a triangle [Fig.~\ref{fig:triangle}(b)].

Choose $(\chi_1,\chi_2,\chi_3)=(+1,-1,+1)$. On input
$(k,s)$, source $j$ sends a sign triple $v_j\in\{\pm1\}^3$ drawn
uniformly subject to $v_{jk}=s$ and $\prod_i v_{ji}=\chi_j$.
The coordinatewise product reproduces Eq.~\eqref{eq:table}
on both path edges. Flipping one sign of the product
on $31$ gives $Q=2/3$.

Conversely, Eq.~\eqref{eq:erase} makes the distribution of
classical messages independent of the axis after averaging
over the sign. Given a message, draw one sign for each
axis independently from its posterior. This preserves
all observed statistics~\cite{supplement}. Two of the three
triples must have the same parity. Their product is even
and differs from every allowed outcome on at least one
axis. Hence $Q\le2/3$.

\begin{lemma}[Rigidity of a perfect edge]\label{lem:rigid}
If $Q_{jl}=1$, the sign operators
$S_{ak}=\operatorname{sign}(\Delta_{ak})$ at either end
$a\in\{j,l\}$ are reflections on $\operatorname{supp}\omega_a$
with
\begin{equation}
 S_{ax}S_{ay}S_{az}=\chi_a I,\qquad
 \chi_a^4=1,\qquad \chi_j\chi_l=-1.
 \label{eq:chirality}
\end{equation}
Real roots give commuting triples of opposite parity.
Imaginary roots $\chi_j=\chi_l=\ii h$ give Pauli triples of the same handedness $h=\pm1$, each unitarily equivalent to $(X,hY,Z)\otimes I$.
\end{lemma}

Perfect prediction requires orthogonal supports for the
two signs at each source. On the joint support,
$T_{jl}(k)=S_{jk}\otimes S_{lk}$. These sharp observables
belong to a single measurement, so they commute and
multiply to $-I$. Hence $(S_{jx}S_{jy}S_{jz})\otimes(S_{lx}S_{ly}S_{lz})=-I$,
which forces both factors to be scalar unitaries.
At either endpoint, $S_xS_y=\chi S_z$ and its adjoint
give $S_xS_yS_x=\chi^2S_y$. Conjugating again yields
$\chi^4=1$; by cyclic permutation,
all three pairs share the commutation sign $\chi^2$~\cite{supplement}.

On a perfect edge, Eq.~\eqref{eq:chirality} gives
$\chi_l=-\overline{\chi_j}$. Along a perfect path,
classical parities alternate and Pauli handedness
is preserved. The same parity at both ends forces
$r\le0$ [Fig.~\ref{fig:triangle}(b)], whereas a shared
handedness permits $r=1$ [Fig.~\ref{fig:triangle}(c)].
Thus any $r>0$ certifies a common handedness at $A=0$.

\textit{Frustration in real quantum theory.}---%
How much can errors on the path improve the closing
score? Classically $r\le A$ by Lemma~\ref{lem:cl}.
For fixed $A$ in $[0,A_*]$ the largest real quantum score is
\begin{equation}
 R(A)=\frac{\sqrt{8A(3-A)}-A}{3},\qquad
 A_*=\frac{3-\sqrt6}{2}.
 \label{eq:R}
\end{equation}

Let $\mathcal P_{\mathbb F}$ be the set of conditional
distributions for all input pairs, including unequal axes,
and $Q_{\mathbb F}$ the maximum mean score in theory
$\mathbb F$. For quaternionic systems we use the canonical
Euclidean Jordan composite~\cite{barnum2020composites}.

\begin{theorem}[Exact real quantum bound]\label{thm:global}
The sets and maximum scores satisfy
\begin{equation}
\begin{gathered}
 \mathcal P_{\mathbb R}=\mathcal P_{\mathbb H}
 \subsetneq\mathcal P_{\mathbb C},\\
 \frac23=Q_{\mathrm{cl}}
 <Q_{\mathbb R}=Q_{\mathbb H}
 =\sqrt{\frac23}<Q_{\mathbb C}=1.
\end{gathered}
\label{eq:ladder}
\end{equation}
In the $(A,r)$ projection, for $0\le A\le A_*$ and
$0\le r\le 1$, the sharp real and quaternionic bound is
\begin{equation}
 r\le R(A)
 \quad\Longleftrightarrow\quad
 Q^2+2b^2\le\frac23.
 \label{eq:ellipse}
\end{equation}
Four real dimensions per source and separable
measurements suffice to attain the entire arc
$r=R(A)$. In every real realization on this arc
with $A>0$, exactly one of the two path edges is
perfect and $\operatorname{rank}\omega_j\ge4$ at every source.
\end{theorem}

\begin{figure}[t]
\centering
\includegraphics[width=\columnwidth]{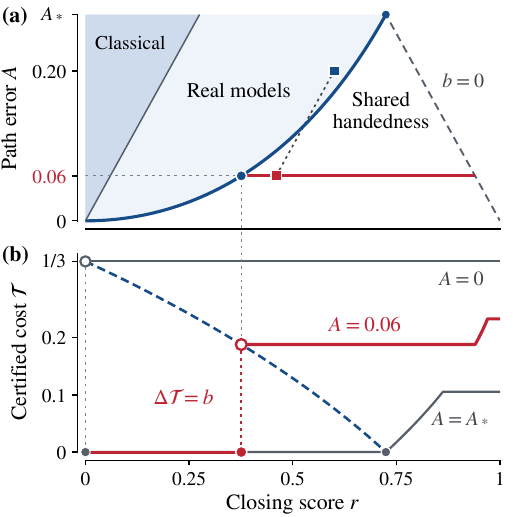}
\caption{(a) In the $(A,r)$ projection the real quantum
region $r\le R(A)$ contains the darker classical wedge
$r\le A$. The dotted segment joins two points with
$Q=0.80$. Only the lower point certifies shared handedness
from these scores.
(b) At $r=R(A)$ the certified cost $\TT=\TT_\infty$
is zero (filled circles). The dashed blue curve traces the
right limits $G(A)=b$ at the crossings as $A$ varies
from $0$ to $A_*$. For $A=0.06$ (red),
the plateau at $G(A)$ extends from the real boundary
to $b=0$ and has width $3G(A)$.}
\label{fig:phase}
\end{figure}

For small $A$ the real optimum grows as $\sqrt{8A/3}$,
compared with $A$ classically. Complex qubits reach
unity even at $A=0$. The mean score alone can miss
this distinction. Both $(A,r)=(0.20,0.60)$ and
$(0.06,0.46)$ give $Q=0.80$, yet only the first admits
a real realization [Fig.~\ref{fig:phase}(a)]. The projection hides
the split of~$A$. On the arc with $A>0$, errors on
both path edges exclude a real realization.

To see how parity constrains noisy comparisons, consider
an auxiliary experiment. Purify each real average~state
$\omega_j$ as $\ket{\sqrt{\omega_j}}$ and send one half
to each incident measurement. The three measurements
now act on disjoint pairs, so their outcomes have a joint
distribution. Their coordinatewise product has odd parity.
Hence $\sum_k z_k\le1$ for $z_k=\EE\prod_e t_{e,k}$.
A matrix Cauchy--Schwarz bound relates these moments to
the observed correlations (End Matter). Weighting the
closing edge by $0<\lambda\le1$ gives
\begin{equation}
 (Q+b)+\lambda(Q-b)\le L_\lambda
 =\sqrt{1+\tfrac23\lambda+\lambda^2}.
 \label{eq:tangent}
\end{equation}
The point of tangency moves from the perfect path at
$\lambda=0$ to the maximum mean score at $\lambda=1$.
The envelope is the arc in Eq.~\eqref{eq:ellipse}.

The two measurements on the third signal come from the
$2\times3$ magic rectangle~\cite{suzuki2026,essayag2026rectangle}.
At $\lambda=1$ the optimal mean score equals the known
bias of this game. The bound holds for arbitrary independent
sources and joint measurements on each pair, even when
all three comparisons are noisy.

Sources 1 and 2 send even and odd sign triples, respectively.
The two measurements correspond to triples of real
reflections, $G$ of even parity and $J$ of odd parity,
with $\{G_k,J_k\}=2I/3$. Source 3 prepares $(I+sK_k)/4$
with $K_k=(G_k+\lambda J_k)/L_\lambda$. The receiver
measures $G$ for pair $23$ and $J$ for pair $31$.
This gives $E_{12}=0$, $E_{23}=A$, and $r=R(A)$.
For $A>0$, equality forces the two incident comparisons
to use distinct local observables at the same source
for all three axes. This fixes the perfect edge and
gives the rank bound~\cite{supplement}.

In the complex embedding, real and quaternionic systems
have local antiunitary symmetries with $\Theta^2=I$
and $\Theta^2=-I$, respectively.
Appending a maximally mixed qubit with an antiunitary
squaring to $-I$ interchanges the two symmetries while
preserving every conditional probability~\cite{supplement}.

Where does entanglement enter? If every effect on
one edge had positive partial transpose, the auxiliary
experiment would give the real bound. Thus $r>R(A)$
requires an effect with negative partial transpose on
\emph{each} edge~\cite{bennet2014,peres1996,kam2026,supplement}.

\textit{The cost of reversing transposition.}---%
Given the transposed ensemble at source $j$, how closely
can a single quantum channel $\Lambda$ recover the original
states without knowing $k$ or $s$? In this comparison of
ensembles~\cite{jencova2016}, a change of transpose basis
can be absorbed into $\Lambda$. Define the trace distance
$d_{k,s}(\Lambda)=\tfrac12\norm{\rho_j(k,s)-\Lambda(\rho_j(k,s)\T)}_1$.
The optimal mean and worst-case errors are
\begin{equation}
 D_j=\min_\Lambda\EE_{k,s}d_{k,s}(\Lambda),\quad
 D_j^\infty=\min_\Lambda\max_{k,s}d_{k,s}(\Lambda).
 \label{eq:D}
\end{equation}
The mean gives all six inputs equal weight.

Let $F_j(h)$ be the maximum mean overlap with the target
states $(I+sP_k(h))/2$ over decoding channels from
system $j$ to a qubit. The sources share a handedness
if a single sign $h$ gives a positive fidelity advantage
$H_j(h)=F_j(h)-F_j(-h)$ at every source.
Each fidelity uses its own optimal decoder.
Conjugating the composition of optimal recovery and
decoding reverses the target handedness at a mean
fidelity loss of at most $D_j$. Together with the universal
bound for Eq.~\eqref{eq:erase}, this gives~\cite{supplement}
\[
 |H_j(h)|\le D_j\le D_j^\infty\le\tfrac13.
\]

The discontinuity is already visible for a perfect path.
At $r=0$, a classical realization has zero recovery cost.
Any $r>0$ forces every source to send the six Pauli
eigenstates up to a fixed ancilla (Lemma~\ref{lem:rigid}).
The six qubit states have second moment $\Pi_{\mathrm{sym}}/3$,
where $\Pi_{\mathrm{sym}}$ projects onto the symmetric subspace.
The mean recovery fidelity is therefore
$\tr(J\Pi_{\mathrm{sym}})/3\le2/3$ for a qubit channel
with Choi matrix $J$ of trace two. Testing each output
against its target gives $D_j\ge1/3$, so
$D_j=D_j^\infty=1/3$ at every source.

At fixed $(A,r)$ the sharp common bounds are
\begin{equation}
 \begin{aligned}
 \HH&=\inf\max_{h=\pm1}\min_j[H_j(h)]_+,\\
 \TT&=\inf\min_j D_j,\qquad
 \TT_\infty=\inf\min_j D_j^\infty.
 \end{aligned}
 \label{eq:guarantees}
\end{equation}
Here $[x]_+=\max\{x,0\}$. The infima are taken over all finite-dimensional independent complex realizations compatible with $(A,r)$,
including every split of $A$. The sign maximizing the advantage
may depend on the realization. Thus $0\le\HH\le\TT\le\TT_\infty\le1/3$.
On the real boundary the imbalance
\begin{equation}
 G(A)=\left.b\right|_{r=R(A)}=\frac{1-A-R(A)}{3}
 \label{eq:G}
\end{equation}
decreases from $1/3$ at $A=0$ to zero at $A=A_*$.

\begin{theorem}[Certification jump]\label{thm:jump}
Fix $0\le A\le A_*$ and $0\le r\le1$. Let $\hat u$ be the
median of $A/2$, $A$ and $1-r$. The sharp recovery bounds are
\begin{equation}
 \TT=\TT_\infty=
 \begin{cases}
  0, & 0\le r\le R(A),\\
  G(\hat u), & R(A)<r\le1.
 \end{cases}
 \label{eq:costjump}
\end{equation}
Above the boundary every realization has a common
handedness $h$. Let $u_j=\min_{l\ne j} E_{jl}$ be the
smaller error incident on source $j$. Then
\[
 D_j\ge G(u_j)\ge G(A)+\tfrac23 u_2.
\]
On the plateau $R(A)<r\le1-A$ (nonempty for $A<A_*$),
\[
 \HH=\TT=\TT_\infty=G(A).
\]
Attaining any of these minima on this plateau requires
$u_2=0$. All path error then lies on one edge.
\end{theorem}

At fixed $A$ all three guarantees vanish at $r=R(A)$.
Write $\Delta$ for the jump from this value to the right
limit. With $Q$ and $b$ evaluated at the crossing,
\begin{equation}
 \begin{gathered}
 \Delta\HH=\Delta\TT=\Delta\TT_\infty=b,\\
 Q^2+2(\Delta\TT)^2=\tfrac23.
 \end{gathered}
 \label{eq:jumpellipse}
\end{equation}
For $A<A_*$ the plateau ends at $b=0$. Its width
$1-A-R(A)=3G(A)$ is three times the jump height [Fig.~\ref{fig:phase}(b)].
For the two points with $Q=0.80$ in Fig.~\ref{fig:phase}(a),
the certified cost is zero at $A=0.20$ and
$G(0.06)\simeq0.1880$ at $A=0.06$.

\textit{Why the bound jumps.}---%
Suppose first that $E_{12}=0$ and $E_{23}=A$.
On the commuting branch of Lemma~\ref{lem:rigid}, each
effect on $12$ is a sum of product projections on
$\operatorname{supp}(\omega_1\otimes\omega_2)$. The partial
transpose argument gives $r\le R(A)$. Above the arc, sources 1
and 2 must therefore supply ideal Pauli frames with the
same $h$.

Comparing source 3 with either frame induces a qubit
decoder (End Matter). At the crossing for $A$,
put $c=Q+b$ and $q=Q-b$. The comparison on $23$
gives $x=2F_3(h)-1\ge c$. The tangent to the real
boundary in Eq.~\eqref{eq:tangent} also bounds the two
decoder scores, $x+\lambda y\le c+\lambda q$, where
$y=2F_3(-h)-1$. Thus $y\le q$ and
$D_3\ge H_3(h)\ge(c-q)/2=G(A)$, taking
$\lambda\downarrow0$ at $A=0$.

When both path edges are noisy, the more accurate
one supplies a Pauli reference above the arc. Moving
error onto this edge at fixed $A$ improves the other
comparison more than it degrades the reference.
Thus $H_j(h)>G(A)$ at every source (End Matter).
The proof in Secs.~S3 and S4 of the Supplemental Material~\cite{supplement}
uses exact algebraic certificates and rigorous interval bounds.

The jump can occur with all three sources fixed.
Take ideal Pauli states and noisy Bell measurements with
path visibilities $1$ and $c$, and vary only $\nu_{31}$. Every probability is affine
in $r$ and each $D_j$ remains $1/3$.

At $r=R(A)$ the full distribution also admits a real
realization with $D_j=0$ for all $j$~\cite{supplement}.
For $A<A_*$, an arbitrarily small increase in $r$
certifies $D_j\ge G(A)>0$ at every source.

\textit{Local recovery.}---%
If $\min_j D_j=G(A)$ on the plateau, one path edge is
perfect and joins two ideal Pauli sources with fixed
ancillas. Hence, up to permutation,
\[
 (D_1,D_2,D_3)=\left(\frac13,\frac13,G(A)\right).
\]

Above the boundary, $G(u_j)$ is sharp at any specified
source $j$ for fixed edge errors. This source chooses
a body diagonal of the cube uniformly at random and
sends its label with the qubit. Tilting each signed
axis toward its reflection in the plane normal to that
diagonal gives recovery error $G(u_j)$ on every input
(End Matter). The other two sources send ideal Pauli
states. The common bound is $G(u_*)$, where $u_*=\max_j u_j$
is the median of the three errors.

At fixed $(A,r)$, an equal split maximizes $u_2$.
Concentrating $A$ on one path edge maximizes $u_j$ at
its outer end. Optimizing separately at each
source above the boundary gives
\begin{equation}
 \inf D_j=\inf D_j^\infty=
 \begin{cases}
  G(A/2), & j=2,\\
  G(\min\{A,1-r\}), & j=1,3 .
  \end{cases}
 \label{eq:localcost}
\end{equation}
The three infima need not occur in the same realization.
Taking the smallest gives $G(\hat u)$ in Eq.~\eqref{eq:costjump}.
At $A_*$, the common jump vanishes, yet the jump at
the middle source is still $G(A_*/2)=(2\sqrt6-3)/18$.

\textit{Finite-data test.}---%
Assume fixed memoryless devices, independent sources,
and exact axis hiding. We randomly interleave $1800$
closing trials with $3000$ path trials, each independently
testing edge $12$ or $23$ with equal probability.
Let $X_1,X_2,Y$ count mismatches on edges $12,23,31$, respectively. Accept when
\begin{equation}
 \max\{X_1,X_2\}\le25,\qquad 3(X_1+X_2)+Y\le416 .
 \label{eq:counts}
\end{equation}
For any model outside the region $p_{12},p_{23}\le1/40$,
$r>R(A)$, the probability of acceptance is below $3.263\%$.
Within this region the three sources share a handedness
$h$ and each satisfies~\cite{supplement}
\begin{equation}
 D_j\ge H_j(h)\ge G(3/40)=\frac{19-\sqrt{78}}{60}>\frac16.
 \label{eq:finitegap}
\end{equation}
The test thus certifies more than half the maximum cost at every source.

At $1\%$ mismatch on each path edge and $r=0.53$,
the test passes with probability $96.58\%$.
For these probabilities, using both path errors separately
raises the sharp bound from $G(0.06)\simeq0.1880$
to $G(0.03)\simeq0.2329$. The End Matter gives a
criterion in terms of the underlying probabilities
for imperfect axis hiding and weak source correlations.

\textit{Discussion.}---%
If the sources share a fair bit on each trial, even
perfect comparisons are compatible with zero recovery
cost. The bit selects a common Pauli handedness
\mbox{$h=\pm1$}, with no local record of the choice.
Since $(-Y)\otimes(-Y)=Y\otimes Y$, the Bell measurements
still reproduce Eq.~\eqref{eq:table}. For two $y$ inputs,
both marginals are $I/2$, yet $\langle Y\otimes Y\rangle=ss'$.
All six states at each source are real, so the identity
channel recovers them exactly.

With independent sources and $0<A<A_*$, every real
realization on the arc has a perfect path edge joining
commuting triples of opposite parity. On the adjacent
plateau, attaining $\min_j D_j=G(A)$ again requires
a perfect path edge. It now joins two ideal Pauli frames
of the same handedness.

Global conjugation leaves the absolute sign undetermined.
Pairwise comparisons can certify agreement on that sign
and bound the cost of undoing conjugation locally.
For fixed ideal Pauli sources, each $D_j$ stays at $1/3$
as one measurement varies smoothly. The sharp lower bound
certified for all three sources can jump from zero to
the error imbalance at the crossing.

\begin{acknowledgments}
This work was supported by Hebei University of Science and Technology under Starting Grant No.~81/1181298.
\end{acknowledgments}

\textit{AI use disclosure.}---%
We used OpenAI GPT-6 Astra under our direction to assist
with mathematical proofs, numerical calculations, and the
plotting code for Fig.~\ref{fig:triangle}. We independently
verified all proofs, numerical results, and the figure, and
take full responsibility for this work.

\bibliography{references}
\onecolumngrid
\section*{End Matter}
\twocolumngrid

\textit{Auxiliary experiment.}---%
Fix $k$. Weight the preparation and measurement operators
by $\W_j(L)=\omega_j^{1/4}L\omega_j^{1/4}$. For
$K_{jk}=\omega_j^{-1/2}\Delta_{jk}\omega_j^{-1/2}$
on $\operatorname{supp}\omega_j$, write
\begin{equation}
 v_j=[\W_j(K_{jk})],\quad
 \mathsf T_{jl}=[(\W_j\otimes\W_l)(T_{jl}(k))].
 \label{eq:em_vec}
\end{equation}
Brackets denote coordinates in real matrix units or,
for complex systems, orthonormal Hermitian bases. Then
$C_{jl}(k)=v_j\T\mathsf T_{jl}v_l$ and
$\mathsf T_{lj}=\mathsf T_{jl}\T$. Since
$\F{\W_j(L)}^2\le\tr(\omega_j L^2)$ for Hermitian $L$,
$\norm{v_j},\F{\mathsf T_{jl}}\le1$. Extend the vectors
to unit length and pad the matrices with zeros.

For real systems the auxiliary experiment gives
\[
 z_k=\EE[t_{12,k}t_{23,k}t_{31,k}]
 =\tr(\mathsf T_{12}\mathsf T_{23}\mathsf T_{31}).
\]
For $\mathcal C_k=C_{12}(k)+C_{23}(k)+\lambda C_{31}(k)$,
\begin{equation}
 \mathcal C_k\le 1+L_\lambda+\frac{\lambda}{L_\lambda}
 \left(z_k-\tfrac13\right).
 \label{eq:em_matrix}
\end{equation}
Averaging and using $\sum_k z_k\le1$ gives Eq.~\eqref{eq:tangent}.

Set $L=L_\lambda$, $(U,B,C)=(\mathsf T_{21},\mathsf T_{23},\mathsf T_{31})$,
$(u,v)=(v_2,v_1)$, $f=B\T u$ and $g=Cv$.
Cauchy--Schwarz on $v_3$ and $U$ gives
\[
 L\mathcal C_k-\lambda z_k
 \le L\norm{f+\lambda g}+\F{Luv\T-\lambda BC}.
\]
Fix $w=\norm{f+\lambda g}$ and write $m=\lambda f\cdot g\ge
m_0=(w^2-1-\lambda^2)/2$. Bound the squared matrix
norm by a decreasing function for $m\ge w-1$ and a
convex one on $[m_0,w-1]$. The endpoint remainders
are squares (Sec.~S2).

For complex systems transpose one leg of each
purification, placing one transpose on the chosen
edge and two on another. The same contraction gives
a joint distribution if every effect on the chosen edge
has positive partial transpose.

\textit{Decoder bounds and transfer.}---%
At path error $u$ the boundary coordinates are
\[
 c=Q+b=1-\tfrac23u,\qquad q=Q-b=\tfrac{1+2R(u)}3 .
\]
The gap $c-q=2G(u)$ governs the decoder scores
$x=2F(h)-1$ and $y=2F(-h)-1$. Set
$L_i=\mathcal D_h^\dagger(P_i(h))$ and
$O_i=\mathcal D_{-h}^\dagger(P_i(-h))$ for the optimal
decoders. Conjugating the second spin by $Y$ for
$-h$ gives the Choi conditions~\cite{choi1975}
\[
 I+\sum_iL_i\otimes P_i(h)\T\succeq0,\quad
 I-\sum_iO_i\otimes P_i(h)\T\succeq0 .
\]
Sandwich one matrix with $\sqrt\omega\otimes I$ and
take the trace of its product with the other. This gives
$\sum_i\tr(\sqrt\omega L_i\sqrt\omega O_i)\le1$
and, by Cauchy--Schwarz,
\[
 x+\lambda y\le L_\lambda=c+\lambda q .
\]
Thus $x\ge c$ forces $y\le q$ and $H(h)\ge G(u)$.
At $u=0$ take $\lambda\downarrow0$.

The comparison on $jl$ transfers a decoder from $l$ to
$j$, preserving the target handedness. Its observables are
\begin{equation}
 B_i=\tr_l[T_{jl}(i)(I\otimes\sqrt{\omega_l}L_i\sqrt{\omega_l})].
 \label{eq:em_pull}
\end{equation}
Each outcome $t$ defines a rotation
$P_i(h)\mapsto t_iP_i(h)\T$. Summing the rotated
contributions gives a positive Choi matrix (Sec.~S3.A).

\textit{Selecting a frame.}---%
Set $Y_i=\omega^{1/6}K_i\omega^{1/6}$. On a perfect edge
the cubic moment $\gamma=\tr(Y_xY_yY_z)$ equals $\chi$.
Its real part is $\tr(Y_x\{Y_y,Y_z\})/2$ and its
imaginary part is $\tr(Y_x[Y_y,Y_z])/(2\ii)$.
Only the latter changes sign under transposition.

Under noise, $|\Real\gamma|+|\Imag\gamma|\le1$.
Indeed, maximize $\Real[(1-\ii)\tr(ABC)]$ over Hermitian
matrices of unit Schatten $3$-norm. At the maximum $m$,
stationarity gives $m^2\tr A^4=\tr(B^2C^2)$. Multiplying
cyclically and applying Cauchy--Schwarz gives $m\le1$.
Since $\tr|Y_i|^3\le1$, reversing the order and changing
signs gives all four sides of the diamond.

For independent sources the pair moment is
\[
 \Gamma_{jl}=-\Real(\gamma_j\gamma_l)
             =\Imag\gamma_j\,\Imag\gamma_l
             -\Real\gamma_j\,\Real\gamma_l .
\]
Within the diamond, $\Gamma_{jl}=1$ requires opposite
parities $\gamma_l=-\gamma_j=\pm1$ or a common
handedness $\gamma_l=\gamma_j=\pm\ii$, as in
Eq.~\eqref{eq:chirality}.

For $u=A$ and $w=2u_2/3$ the path visibilities are
$1-w$ and $c+w\le1-w$. Since $1-w\ge(1+\sqrt{2/3})/2$,
the same component of $\gamma$ strictly dominates at both
ends of the more accurate edge (Sec.~S3). If the real parts
dominate, their signs are opposite and $\nu_{31}\le q$.
Above the arc the imaginary parts at both ends therefore
dominate with the same sign $h$.

\textit{Why the error concentrates.}---%
For $w=0$ the perfect edge gives $x=1$ at both ends
and $x\ge c$ at the third source by transfer.

For $w>0$ the other edge gains $w$ in visibility.
A neighbor on the more accurate edge admits a decoder
with observables $L_i$ and contractions $K'_i$ satisfying
\[
 \EE_i\norm{\sqrt\omega(1.8K_i-0.8L_i-K'_i)
                  \sqrt\omega}_1\le1.664w .
\]
Replacing $K_i$ by $K'_i$ at this neighbor gives
visibility $\nu'$. The transferred decoder scores at
most $x$, so $\nu'\ge1.8(c+w)-0.8x-1.664w$.

Suppose $x-y\le c-q+0.15w$. Put $p=c-x+0.15w$,
so $q-y\le p$. For $A\ge0.028$ and a dominant imaginary
part of sign $h$ at the tested source, combining the
visibility bound with the decoder for $-h$ gives
\[
 c+0.8p+0.016w\le\nu'\le c+0.8p+0.015w .
\]
Sections S4.B--S4.D cover the full arc and all orientations
at the outer source. At every source $H_j(h)\ge G(A)+u_2/20$,
strictly for $u_2>0$.

\textit{Recovery at one source.}---%
Choose $jl$ with $E_{jl}=u_j=u$. For $u\le0.10$ both
ends share the sign $h$, so $D_j\ge H_j(h)\ge G(u)$
(Sec.~S4.B). For larger $u$, transpose the states at
$j$ and absorb optimal recovery into the measurement.
This conjugates one cubic moment. The visibility drops
by at most $2D_j$ and is bounded by $q$ (Sec.~S4.E). Thus
\[
 c-2D_j\le q,\qquad D_j\ge(c-q)/2=G(u).
\]
Since $u_j\le A-u_2$ and $-G'(u)\ge2/3$ for $u>0$,
the bound rises by at least $2u_2/3$.

For equality write $c=\cos\phi$, $q=\cos(\theta-\phi)$
with $\cos\theta=1/3$ and $0\le\phi\le\theta/2$.
Source $j$ sends a qubit and a classical flag identifying
a uniformly chosen body diagonal of the cube.
Reflection in the plane normal to it moves each axis through
$\theta$. Tilt each Bloch vector through $\phi$ toward
its reflection. With ideal Pauli states at the other
sources, ignoring the flag gives visibility $c$ on both
incident edges. Uniform noise in the Bell measurements
then gives the prescribed errors.

A rotation controlled by the flag turns transposition
into this reflection, leaving a tilt of $\theta-\phi$.
Keeping the flag with probability $\sin\phi/\sin(\theta-\phi)$
and otherwise resampling it uniformly restores the
transverse component. The axial difference $c-q$ gives
trace distance $G(u)$ on every input (Sec.~S4.F).

\textit{Finite-data counting test.}---%
If either path mismatch probability exceeds $1/40$,
its count bounds acceptance by
$\Pr[\mathrm{Bin}(3000,1/80)\le25]<0.0195$.
Otherwise $u_j\le3/40$, giving Eq.~\eqref{eq:finitegap}
above the arc. At or below it, $X_1+X_2$ and $Y$
are independent binomial counts with parameters $A/6$
and $p_{31}\ge[1-R(A)]/3$. Acceptance requires
$X_1+X_2\le50$ and $3(X_1+X_2)+Y\le416$. Bounding both probabilities
from below on each of $1250$ intervals gives an upper
bound of $0.032626$ on acceptance (Sec.~S5).

\textit{Imperfect preparations.}---%
Let each marginal depend only on its own input, with
$3P_{\mathrm{guess}}(k\mid j)\le\kappa$ for a uniform axis
and a hidden uniform sign, including any emitted flags.
For each pair let the trace distance from the product of
its marginals average at most $\delta$ over the common
axis and both signs. Set $\xi=\kappa^2-1$ and
\[
 U(u)=\frac{u+3\delta+\tfrac32\xi}{\kappa^2}.
\]
The marginals share a handedness if
\begin{equation}
 \begin{gathered}
 U(u_*)\le(5-\sqrt{22})/4,\\
 r>\tfrac52 A+\tfrac{93}{400}+18\delta+6.42\xi .
 \end{gathered}
 \label{eq:cal}
\end{equation}
State discrimination duality gives a state $\omega_j$
such that $\kappa\omega_j$ dominates the three sign averages. The auxiliary states
$\omega_j+s\Delta_{jk}/\kappa$ hide the axis and give
edge errors at most $U(E_{jl})$. Two supporting planes
select a common $h$ on the two auxiliary edges of
smallest error (Sec.~S5). For each decoder the excess
overlap above $1/2$ is linear in the sign differences.
The optimized advantage thus scales by $\kappa$, giving
\[
 D_j\ge H_j(h)\ge\kappa G(U(u_j))\ge\kappa/6 .
\]
At the probabilities in the Letter, $\kappa=1.01$
and $\delta=5\times10^{-4}$ give $H_j(h)>0.1893$
at all three sources.

\end{document}

\title{Supplemental Material for\texorpdfstring{\\ }{ }Shared Quantum Handedness from Unentangled Signals}
\author{Xu Chen}
\email{cnc@hebust.edu.cn}
\affiliation{School of Sciences, Hebei University of Science and Technology, Shijiazhuang 050018, Hebei, People's Republic of China}

\author{Xue Ma}
\affiliation{Network Management Center,
China Mobile Communications Group Hebei Co., Ltd., Shijiazhuang 050000, Hebei, People's Republic of China}

\maketitle
\setcounter{secnumdepth}{2}

\noindent
All inverses act on the support of the average state.
Write $\Delta_{jk}=\sqrt{\omega_j}K_{jk}\sqrt{\omega_j}$ with
$-I\preceq K_{jk}\preceq I$. We omit the source index in local
arguments and use $\EE$ for a uniform average. On the four odd
sign triples, $1,t_x,t_y,t_z$ are orthogonal, so
$M_e(t)=(I+\sum_k t_k T_e(k))/4$. Decimals in inequalities
denote exact rationals unless marked as approximations.

Sections~\ref{sec:S1} and \ref{sec:S2} prove Lemmas 1 and 2 and
Theorem~1. With one perfect path edge, Secs.~\ref{sec:readouts}
and \ref{sec:attain} give the jump directly. For general path
errors, Sec.~\ref{sec:S3} selects the branch and
Secs.~\ref{sec:oneedge}--\ref{sec:local} establish the fidelity
and recovery bounds. Section~\ref{sec:S5} treats finite data and
imperfect preparations. The accompanying files in \path{validation/}
contain the exact algebraic certificates.

\section{Classical strategies and perfect comparisons}\label{sec:S1}

\subt{Lemma 1}
Let $p(m\mid k,s)$ be the distribution of the classical message
at one source. By axis hiding, $\mu(m)=\tfrac12\sum_s p(m\mid k,s)$
is independent of $k$. Draw $m$ from $\mu$ and sample the three
signs independently with
$\Pr(v_k=s\mid m)=p(m\mid k,s)/(2\mu(m))$. This reproduces the
joint distribution of $m$ and $v_k$ for each $k$. Two of the three
sign triples have the same parity. Their product differs from every
allowed outcome on at least one axis, so $\sum_e E_e\ge1$ and $Q\le2/3$.

With parities $(+1,-1,+1)$, equal input axes $k$ on a path edge
give the two odd triples satisfying $t_k=ss'$ with probability
$1/2$ each. For unequal axes all four outcomes have probability
$1/4$, as in Eq.~(2). If source 1 reverses its parity with
probability $A$, flipping one coordinate of each even product
gives $(E_{12},E_{23},E_{31})=(A,0,1-A)$.
\subt{Lemma 2}
For $C_{jl}(k)=1$, $I-ss'T_{jl}(k)\succeq0$ annihilates the support
of $\rho_j(k,s)\otimes\rho_l(k,s')$. Fixing a nonzero vector in
$\supp\rho_l(k,+)$ shows that the two supports at $j$ are orthogonal
and span $\supp\omega_j$. Their projectors differ by
$S_{jk}=\operatorname{sign}(\Delta_{jk})$. Thus on the supports
of the average states,
\[
 [S_{jk},\omega_j]=0,\qquad
 \rho_j(k,s)=(I+sS_{jk})\omega_j,\qquad
 T_{jl}(k)=S_{jk}\otimes S_{lk}.
\]
For $Q_{jl}=1$ all three moments are sharp. The bounds
$M_{jl}(t)\preceq(I+t_kT_{jl}(k))/2$ make distinct effects
orthogonal. As they sum to $I$, they are joint spectral projections.
The moments commute and multiply to $-I$, so the local products
are $\chi_j I,\chi_l I$ with $\chi_j\chi_l=-1$. At either end,
$S_xS_y=\chi S_z$ and its adjoint give $S_xS_yS_x=\chi^2S_y$,
hence $\chi^4=1$ by a second conjugation. Cyclic permutation
fixes the same commutation sign for all pairs.

For real $\chi$, the four sign triples of parity $\chi$ label the
joint eigenspaces. Since $\tr(\omega S_k)=\tr\Delta_k=0$,
\begin{equation}
 P_v=\prod_k\frac{I+v_k S_k}{2}
 =\tfrac14\Big(I+\sum_k v_k S_k\Big),\qquad
 \tr(\omega P_v)=\tfrac14 .
 \label{eq:S_sectors}
\end{equation}
For $\chi=\ii h$, $S_x$ interchanges the eigenspaces of $S_z$.
Using $S_x$ to identify them gives $(S_x,S_y,S_z)=(X,hY,Z)\otimes I$
and $\omega=(I_2/2)\otimes\tau$. The pair measurement is the Bell
measurement on the two qubits tensored with the identity.

\section{The real boundary and its equality conditions}\label{sec:S2}

\subt{The supporting line}
For $\W_\omega(L)=\omega^{1/4}L\omega^{1/4}$ as in Eq.~(17),
\begin{equation}
 \F{\W_\omega(L)}^2
 =\tr(\omega L^2)-\tfrac12\F{[\sqrt\omega,L]}^2
 \le\tr(\omega L^2)\le1
 \label{eq:S_Wnorm}
\end{equation}
for a Hermitian contraction $L$. Equality throughout means that $L$
commutes with $\omega$ and squares to $I$ on its support.

In the notation of the End Matter set $w=\norm{f+\lambda g}$,
$m=\lambda f\cdot g$ and $m_0=(w^2-1-\lambda^2)/2$.
In bases starting with $u,v$, the first entry of $BC$ is $f\cdot g$.
The rest of its row contributes at most $1-\norm g^2$ to
$\F{BC}^2$ and the other rows at most $1-\norm f^2$.
Since $2(m-m_0)=1-\norm f^2+\lambda^2(1-\norm g^2)$,
\[
 \F{Luv\T-\lambda BC}^2\le
 \min\{L^2-2Lm+\lambda^2,\ (L-m)^2+2(m-m_0)\}.
\]
Set $d=L(1+L-w)-\lambda/3$. The bounds agree at $m=w-1$.
Above this point the first decreases. Below it the second is
convex on $[m_0,w-1]$. For $w<1-\lambda$ only the first case
occurs since $m_0>w-1$. At the endpoints,
\[
 d-(L-m_0)=\tfrac12(w-L)^2,\qquad
 d^2-[L^2-2L(w-1)+\lambda^2]=(d-1)^2 .
\]
Since $L-m_0\ge L-\lambda>0$, this proves Eq.~(18).

\subt{The ellipse}
Differentiating $L_\lambda$ gives the point of tangency
\[
 (c,q)=(Q+b,Q-b)=(L_\lambda-\lambda L'_\lambda,L'_\lambda)
 =\frac{(1+\lambda/3,\lambda+1/3)}{L_\lambda}.
\]
Using $Q+b=1-2A/3$ and $Q-b=(1+2r)/3$ gives
\begin{equation}
 27(Q^2+2b^2-2/3)=(3r+A)^2-8A(3-A).
 \label{eq:S_ellipse_id}
\end{equation}
As $\lambda$ increases from $0$ to $1$, $A$ runs from $0$ to
$A_*$. The tangents give $r\le R(A)$, taking $\lambda\downarrow0$
at $A=0$. The last tangent gives $Q\le\sqrt{2/3}$ for all $A$.

\subt{Four dimensions suffice}
Index a real basis by the four even sign triples
$(+++),(+--),(-+-),(--+)$.
Let $G_k$ be diagonal with their $k$th entries and set~\cite{suzuki2026,essayag2026rectangle}
\begin{equation}
 J_k=-OG_kO\T,\qquad
 O=\frac1{\sqrt3}
 \begin{pmatrix}
 0&1&1&1\\-1&0&1&-1\\-1&-1&0&1\\-1&1&-1&0
 \end{pmatrix}.
 \label{eq:S_rect}
\end{equation}
The two triples have opposite parities. Direct multiplication gives
$OO\T=I$, $\{G_k,J_k\}=2I/3$ and
$\tr(G_kJ_m)=4\delta_{km}/3$.
Thus $K_k=(G_k+\lambda J_k)/L_\lambda$ is a traceless reflection.
Use $(I+sG_k)/4$, $(I-sG_k)/4$ and $(I+sK_k)/4$ at sources $1,2,3$.
Measure $(G,-G)$ on $12$, $(-G,G)$ on $23$ and $(J,G)$ on $31$.
Multiplying the local outcomes coordinatewise gives an odd sign triple
with $(C_{12},C_{23},C_{31})=(1,c,q)$ on every axis. For unequal
axes, orthogonality makes all three first moments vanish. This gives
Eq.~\eqref{eq:S_continuous_table}. Mixing the outcome on $31$ with a
uniformly random odd triple realizes every $0\le r\le R(A)$.

\subt{Equality and the perfect edge}
For $0<\lambda\le1$ equality requires Eq.~(18) to be tight on
every axis. The two squares above leave two cases.

If $m=m_0$, then $w=L$, $\norm f=\norm g=1$ and $f\cdot g=1/3$.
Hence $B=uf\T$, $C=gv\T$, $U=uv\T$ and $v_3=(f+\lambda g)/L$.
The correlations are $(1,c,q)$.

If $m=w-1$, then $d=1$, $w=1+\lambda q$ and $\F{BC}=1$.
Equality in the product norm and alignment with $v_3$ give
\[
 B=u'v_3\T,\quad C=v_3(v')\T,\quad
 U=Luv\T-\lambda u'(v')\T
\]
for unit $u',v'$. Set $a=u\cdot u'$ and $b'=v\cdot v'$.
Then $w=a+\lambda b'$ and $m=\lambda ab'$, so
$(1-a)(1-\lambda b')=0$. The first factor gives $(c,1,q)$.
The second requires $\lambda=b'=1$ and gives
$(\sqrt{2/3},\sqrt{2/3},1)$.

All three matrices have rank one and unit Frobenius norm. On the
perfect edge the local factors agree up to signs with the vectors
in Eq.~(17). At the remaining source $j$ the factors are $f,g$ in
the first case, $Lv-\lambda v',v'$ for $a=1$, and $Lu-u',u'$ for
$\lambda=b'=1$. Their inner product is $1/3$ and $v_j$ is their
normalized weighted sum. Perfect correlation excludes the added
components at both endpoints. The remaining vector lies in the
span of two local factors supported on the original space.

By Eq.~\eqref{eq:S_Wnorm}, each moment squares to $I$ and commutes
with the product state. Removing the weights preserves factorization.
The two real factors have the same transpose symmetry. Antisymmetric
factors give zero correlation with the prepared states, so we can
normalize both to reflections. Conjugation preserves the product
state and each marginal. As in Lemma~2, sharpness and odd parity
force each local triple to commute and have product $\pm I$.
Choose the signs of both factors together on each axis as above.

On each axis the two local observables are nonparallel at just
one source. This must be the same source for all three axes.
Otherwise some source has nonparallel observables on just one axis.
Agreement up to signs on two axes and fixed parity force agreement
up to sign on the third, contradicting the overlap $1/3$. Thus one
edge is perfect. Since $r\le R(A_*)<1$, it lies on the path and
the other path edge has error $A>0$.

At the source with distinct measurements, removing the weights gives
$K_k=(G_k+\lambda J_k)/L_\lambda$ with $K_k^2=I$, hence
$\{G_k,J_k\}=2I/3$. Conjugation by $G_k$ preserves the average state
and sends $J_k$ to $2G_k/3-J_k$. Thus $\langle J_k\rangle=\langle G_k\rangle/3$
and conversely $\langle G_k\rangle=\langle J_k\rangle/3$.
Both vanish. By Eq.~\eqref{eq:S_sectors}, each source has four sectors
of weight $1/4$, so every average state has rank at least four.

\subt{Real and quaternionic statistics}
In the complex embedding, a local antiunitary $\Theta_j$ fixes the
states of unit trace, with $\Theta_j^2=I$ for real systems and
$\Theta_j^2=-I$ for quaternionic systems. In the canonical Euclidean
Jordan composite of quaternionic dimensions $m,n\ge2$, preparations
are tensor products and joint effects are positive contractions
fixed by $\Theta_j\otimes\Theta_l$ on $\mathbb C^{4mn}$~\cite{barnum2020composites}.

Append $I_2/2$ independently at each source and extend the effects
by the identity. For $J(z,w)=(-\bar w,\bar z)$ we have
$(\Theta_j\otimes J)^2=-\Theta_j^2\otimes I$, exchanging the
symmetries while preserving all probabilities. A real line embeds
in $\mathbb R^2$. In the reverse direction use a basis fixed by the
new real structure. The perfect complex strategy completes Eq.~(6).

\subt{Partial transposition of a measurement}
In a complex realization mark one leg of each purification and
transpose every effect on its marked legs. The identity
\[
 \bra{\sqrt\omega}X\otimes Y\T\ket{\sqrt\omega}
 =\tr[\W_\omega(X)\W_\omega(Y)]
\]
reproduces the contraction in Eq.~(18). Mark one leg of the chosen
edge and both legs of a second edge. Full transposition preserves
positivity. If all effects on the chosen edge have positive partial
transpose, the three measurements admit a joint distribution and
the real bound follows~\cite{peres1996,kam2026}. Thus $r>R(A)$
requires an effect with negative partial transpose on each edge.

\subt{A direct recovery bound}
Set $W_\lambda=Q+b+\lambda(Q-b)-L_\lambda$ and take $w_e=\lambda$
on $31$ and $w_e=1$ elsewhere. For any edge $e$ incident on $j$,
\[
                  2w_eD_j\ \ge\ [W_\lambda]_+ .
\]
Work on the supports of the average states in an eigenbasis of
$\omega_j$. Apply the adjoint of an optimal recovery channel at $j$
to the effects on $e$, giving a POVM $N$. Use $N^{\mathsf T_j}$ in
the matrix bound. The real diagonal weight at $j$ makes the weighted
Frobenius norms invariant under this partial transpose. Marking the
leg at $j$ on $e$ restores $N$ in the auxiliary experiment. Of the
other two measurements one is fully transposed and one unchanged.
The supporting inequality therefore holds, with only the visibility
on $e$ modified. Recovery from the transposed states at $j$ changes
it by at most $2D_j$ by Eq.~\eqref{eq:S_quant_arc}. At the outer
sources the tangent at $A$ gives $D_1,D_3\ge[r-R(A)]_+/3$, taking
$\lambda\downarrow0$ for $A=0$.

\section{Choosing a common frame}\label{sec:S3}

For $0\le A\le A_*$ the same component of the cubic moment
dominates at both ends of the more accurate path edge. Dominant
real parts force $r\le R(A)$. Above the arc this edge supplies
a Pauli reference of handedness $h$.

\subsection{Decoders and cubic moments}\label{sec:readouts}
Write $x=2F(h)-1=\max_L\EE_i\tr(\Delta_i L_i)$ and $y=2F(-h)-1$.
Let $L_i,O_i$ be the target Pauli observables pulled back by the
optimal decoders for $h,-h$, respectively. Conjugating the second
spin by $Y$ for $-h$ gives the Choi conditions
\[
 I+\sum_i L_i\otimes P_i(h)\T\succeq0,\qquad
 I-\sum_i O_i\otimes P_i(h)\T\succeq0 .
\]
Sandwich the first matrix with $\sqrt\omega\otimes I$ and take
the trace of its product with the second. Positivity gives
$\EE_i\langle\W(L_i),\W(O_i)\rangle\le1/3$.

At error $0\le u\le A_*$ the point of tangency and normalized
weights in Sec.~\ref{sec:S2} are
\begin{equation}
 c=1-\tfrac23u,\quad q=\tfrac{1+2R(u)}3,\qquad
 (\alpha,\beta)=\frac{(1,\lambda)}{L_\lambda},\quad
 \beta=\sqrt{u(3-u)/2}.
 \label{eq:arcpar}
\end{equation}
Then $c=\alpha+\beta/3$, $q=\beta+\alpha/3$ and $c-q=2G(u)$.
The mean squared norm of $\alpha\W(L)+\beta\W(O)$ is at most
$\alpha^2+\beta^2+2\alpha\beta/3=1$. Taking its inner product with
$\W(K)$ gives the first relation below. Differentiating
$c+\lambda q=L_\lambda$ gives the other two,
\begin{equation}
 \alpha x+\beta y\le\alpha c+\beta q=1,\qquad
 R'(u)=1/\lambda,\qquad -G'(u)=(1+1/\lambda)/3\quad(u>0).
 \label{eq:readellipse}
\end{equation}
At $x=1$ the limit $\lambda\downarrow0$ gives $y\le1/3$.

To transfer a decoder $\mathcal D_l$ as in Eq.~(19), set
$L_i=\mathcal D_l^\dagger(P_i(h))$ and
$\Phi(H)=\sqrt{\omega_l}\mathcal D_l^\dagger(H)\sqrt{\omega_l}$.
Rotate the spin in $2(\id\otimes\Phi^*)(M_{jl}(t))$ by
$P_i(h)\mapsto t_iP_i(h)\T$. Odd parity makes this a proper rotation.
Summing over $t$ gives $I+\sum_i B_i\otimes P_i(h)\T\succeq0$.
Its partial trace over the spin is $2I$, so half this matrix is
the Choi matrix of the decoder's unital adjoint at $j$. In the
coordinates of Eq.~(17),
$[\W_j(B_i)]=\mathsf T_{jl}(i)[\W_l(L_i)]$.
For a POVM with outcomes of fixed parity, insert its effects
between the square roots of $\omega_l$ and multiply each outcome
coordinatewise by $t$. This reverses the parity.

\subt{Parity and handedness}
Dilate each $K_i$ to a reflection with diagonal blocks $K_i,-K_i$
and off-diagonal blocks $\sqrt{I-K_i^2}$. Use a separate copy for
each axis, act as the identity on the other copies and extend
$\omega$ by zero. Products of distinct axes compress to the original
products since a return from a copy requires a repeated axis.
We also take a common projective dilation for each joint measurement.
The comparison bounds thus apply to arbitrary Hermitian contractions.

On the dilated space $K_i^2=I$. For cyclic $(i,j,k)$ write
$K_jK_k=C_i^++\ii C_i^-$, where
$C_i^+=\{K_j,K_k\}/2$ and $C_i^-=[K_j,K_k]/(2\ii)$.
For $\chi=\pm1$ the four sign triples with $\prod_i v_i=\chi$
give the POVM
\[
 F_v=\frac1{16}\left(I+\sum_i v_iK_i\right)^2
     =\frac14\left(I+\sum_i v_i\,\frac{K_i+\chi C_i^+}{2}\right).
\]
Indeed $v_jv_k=\chi v_i$, so $\sum_v F_v=I$ and
$\sum_v v_iF_v=(K_i+\chi C_i^+)/2$.

For a qubit target replace the signs by transposed Pauli matrices.
Since $P_j(h)\T P_k(h)\T=-\ii h P_i(h)\T$,
\[
 \frac14\left(I+\sum_i K_i\otimes P_i(h)\T\right)^2
   = I+\sum_i\frac{K_i+hC_i^-}{2}\otimes P_i(h)\T .
\]
Half this matrix has partial trace $I$ over the spin. It is
therefore the Choi matrix of a unital completely positive map,
giving a qubit decoder with observables $(K_i+hC_i^-)/2$.
In the cross terms the commuting signs select the anticommutator
$K_jK_k+K_kK_j$, and the anticommuting Pauli matrices select
the commutator $K_jK_k-K_kK_j$.

\subt{The diamond of cubic moments}
Put $X=\omega^{1/3}$ and $Y_k=\sqrt X K_k\sqrt X$.
For a perfect edge, $K_k=S_k$ commutes with $\omega$ and
$\gamma=\tr(Y_xY_yY_z)=\chi$.
In general $-X\preceq Y_k\preceq X$, so in an eigenbasis of $Y_k$
its absolute eigenvalues are bounded by the diagonal entries of $X$.
Consequently
\[
 \tr|Y_k|^3\le\mu_k:=\tr(XY_k^2)\le\tr(\omega K_k^2)\le1.
\]
The middle inequality follows in an eigenbasis of $X$ from
$3a^2b\le2a^3+b^3$ and the symmetry of $|(K_k)_{ab}|^2$.

Maximize $\Real[(1-\ii)\tr(ABC)]$ over Hermitian matrices of unit
Schatten $3$-norm in the given dimension. At the maximum $m$,
stationarity in $A$ and contraction with $A$ give
\[
 mA|A|=\tfrac12[(1-\ii)BC+(1+\ii)CB],\qquad
 m^2\tr A^4=\tr(B^2C^2)\le\sqrt{\tr B^4\,\tr C^4}.
\]
In the squared trace identity the two terms in $\tr(BCBC)$ cancel.
Multiplying cyclically gives $m\le1$. Rescaling the three factors,
reversing their order and changing the overall sign gives
$|\Real\gamma|+|\Imag\gamma|\le(\mu_1\mu_2\mu_3)^{1/3}\le1-d$,
where $d=1-\EE_i\mu_i$. Independence gives the pair moment and
its spectral deficit,
\[
 \Gamma_{jl}+\ii\Xi_{jl}=-\gamma_j\gamma_l,\qquad
 d_{jl}=1-\EE_i\mu_{ji}\mu_{li}\ge
 \max\{d_j,d_l,d_j+d_l-3d_jd_l\}.
\]
The last bound follows from
$\sum_i(1-\mu_{ji})(1-\mu_{li})\le9d_jd_l$.

At one source put $\Omega=\sqrt\omega$, $U_i=\W(K_i)$,
$\delta_i=1-\F{U_i}^2$, and $\bar\delta=\EE_i\delta_i$.
For cyclic $(i,j,k)$ set $z_i=\tr(\Omega K_i\Omega K_jK_k)$
and $\gamma'=\EE_i z_i$. In comparisons we use $\delta_t$ for
the mean $\bar\delta$ at source $t$.

For these measurements and decoders, let $s_\chi$ be the mean
correlation with the input sign over the six preparations.
On axis $i$ the prediction is $v_i$ for parity $\chi=\pm1$ or the
outcome of $P_i(h)$ on the decoded qubit for $\chi=\ii h$.
Since $\Delta_i=\Omega K_i\Omega$, the first moments give
\[
 \Real\gamma'=s_{+1}-s_{-1},\qquad
 \Imag\gamma'=s_{+\ii}-s_{-\ii}.
\]

\subt{Changing the spectral weight}
The decoder and the cubic moment weight matrix elements by
different powers of $\omega$. The resulting loss satisfies
\begin{equation}
 |\gamma'-\gamma|\le\tfrac{10}{9}\bar\delta,\qquad
 \tfrac89\delta_i\le 1-\mu_i\le\delta_i .
 \label{eq:S_losses}
\end{equation}
In an eigenbasis of $\omega^{1/6}$ use $a,b,e$ for eigenvalues,
with multiplicities. Define
$(M_k)_{ab}=b(a^2-b^2)(K_k)_{ab}$ and
$(N_k)_{ab}=ab(a-b)(K_k)_{ab}$.
The same nonnegative remainder $P=(a-b)^4(a^2+4ab+b^2)$ enters
the two identities with opposite signs,
\begin{equation}
 \begin{aligned}
 9(a^2+b^2)(a^2-b^2)^2&=8(a^3-b^3)^2+P,\\
 9[(a^2+b^2)(a^2-b^2)^2+2a^2b^2(a-b)^2]&=10(a^3-b^3)^2-P.
 \end{aligned}
 \label{eq:S_spectral}
\end{equation}
Put $e_k=1-\tr(\omega K_k^2)$ and
$w_k=\tfrac12\sum_{a,b}(a^3-b^3)^2|(K_k)_{ab}|^2$.
Then $1-\tr U_k^2=e_k+w_k$ and
$1-\mu_k=e_k+\F{M_k}^2$.
Symmetrizing in $a,b$ gives
$\tfrac89 w_k\le\F{M_k}^2\le\F{M_k}^2+\F{N_k}^2\le\tfrac{10}9w_k$.
For the upper bound on $1-\mu_k$ use
$(a^4b^2+a^2b^4)/2\ge a^3b^3$.
In $\gamma'-\gamma$ the coefficient of
$(K_x)_{ab}(K_y)_{be}(K_z)_{ea}$ is one third of
\[
 \sum_{\cyc}a^3b^3-3a^2b^2e^2
 =\sum_{\cyc}\big[b(a^2-b^2)e(a^2-e^2)-ab(a-b)ae(a-e)\big].
\]
Hence $\gamma'-\gamma$ is the cyclic average
of $\tr(M_k K_m M_n^\dagger-N_k K_m N_n^\dagger)$.
Cauchy--Schwarz and $\norm{K_m}_\infty\le1$ give the first bound
in Eq.~\eqref{eq:S_losses}.

\subt{Supporting planes for the cubic moment}
For $X\succeq0$, $\tr X^3=1$, $-X\preceq Y_i\preceq X$ and
commuting reflections with $G_1G_2G_3=I$, put
\[
 \nu=\EE_i\tr(G_iXY_iX),\qquad
 \Gamma+\ii\Xi=\tr(Y_1Y_2Y_3),\qquad d=1-\EE_i\tr(XY_i^2).
\]
On edge $jl$ take $X=X_j\otimes X_l$ and $Y_i=-Y_{ji}\otimes Y_{li}$.
Relabel the outcomes by $t\mapsto-t$ and take a projective dilation
of the resulting POVM. This gives $\nu_{jl},\Gamma_{jl},\Xi_{jl},d_{jl}$.
For a decoder tested against an ideal qubit by a Bell measurement,
write $B=h\Imag\gamma$ and $R_0=|\Real\gamma|$. The two frames
give $(\nu,\Gamma)=(x,B)$ and $(y,-B)$, both with $|\Xi|=R_0$.
The supporting planes take the form
\begin{align}
 |\Xi|&\le3(1-\nu),\qquad
 \Gamma\ge m\nu-a+\theta|\Xi|+\eta d,\label{eq:fixedplanes}\\
 \Gamma&\ge\Gamma_0+M(\nu-c)+\tfrac32d,\qquad
 \Gamma\ge-\Gamma_0+N(\nu-q),\quad 6/227\le u\le A_* .
 \label{eq:pairtang}
\end{align}
The two tangents in Eq.~\eqref{eq:pairtang} bound the comparison
near $c$ and the decoder for $-h$ near $q$. Both follow from
$g(v)=(5v^3-3v)/2-(1-v^2)^{3/2}/\sqrt2$. With
$s_0=\alpha+\beta$ and $j_0=\alpha-\beta$,
\[
 \Gamma_0(u)=g(c)=-g(q)=j_0s_0^2,\qquad
 M=g'(c)=6\alpha s_0,\qquad N=g'(q)=6\beta s_0 .
\]
We suppress the argument $u$ at a fixed tangent.
The coefficients in Eq.~\eqref{eq:fixedplanes} are
\[
\begin{array}{rrrr@{\qquad\qquad}rrrr}
 m&a&\theta&\eta&m&a&\theta&\eta\\ \hline
 6.15&5.15&0&1.5 &5&4.0992&.4&1\\
 6.1335&5.1335&0&0 &5.5&4.5505&.45&1.25\\
 4.25&3.53&.6&0 &6&5.0278&.55&1.25\\
 3.75&3.134&.6&0 &7&6.0291&1&0\\
 6&5.0184&.5&0 &2.5&2.2339&.43&0\\
 4.75&3.901&.5&0 &3.5&2.9326&.55&0\\
 4.5&4.5\sqrt{2/3}&1/3&0 &3.6&3.0324&.6&1.25\\
 4.5&4.5\sqrt{2/3}&.2&1.5 &3.75&3.105&.5&0
\end{array}
\]
The row $(2.04,1.9701,.52,0)$ in Sec.~\ref{sec:oneedge} has
the same form (certificate \texttt{av10}). For each plane take the
list of words $W$ from the corresponding certificate. The letters
$1,\ldots,7$ denote $(G_1,G_2,G_3,X,Y_1,Y_2,Y_3)$ in order, so
$42$ denotes $XG_2$. Exchange axes 2 and 3 to form $V^\pm=W\pm W^{(23)}$.
Use the Gram form $\tr U^\dagger(X+Y_1)V$ on
$(V^+,-\ii\epsilon V^-)$, where $\epsilon$ is the permutation sign.
Average over the six permutations and four even sign changes of
$G,Y$. Reversing the phase changes the sign of $\Xi$.
Cyclicity and $G_iG_j=G_k$ for distinct axes reduce the coefficients
of $(\tr X^3,\nu,\Gamma,1-d,\Xi)$ to $(a-\eta,-m,1,\eta,\pm\theta)$
or $(3,-3,0,0,\pm1)$. Clearing denominators permits integer
elimination. At $\sqrt{2/3}$ the identities lie in $\mathbb Q(\sqrt6)$.
Rounding a block of order $b$ after scaling by $10^{13}$ costs
less than two per entry, so positivity after subtracting $2bI$ suffices.

For Eq.~\eqref{eq:pairtang} set $P=1+2z^2$, $a_z=1-z-2z^2$,
$b_z=3z$, $u=6z^2/P$. Then $(\alpha,\beta)=(a_z,b_z)/P$.
The tables on $[1/15,9/40]$ give the two gaps multiplied by
$15zP^3$ and $(1+z)(1-2z)(1+4z-2z^2)P^3$, respectively.
For Bernstein degrees $n=8,10$, interpolation at $n+1$ rational
points proves each identity. Removing coordinates 0 and 2 (indexed
from zero) makes each Bernstein block positive definite. To restore
them, evaluate $(X+Y_1)V^\pm$ on the construction of Sec.~\ref{sec:S2}
with $X=PI$, $Y_i=a_zG_i+b_zJ_i$, exchanging $a_z,b_z$ for the
second plane. Entries $(0,0),(0,2)$ for $+$ and $(0,2),(0,1)$
for $-$ give two polynomial kernel vectors per block. The identities
have degree at most $n+4$. The minor in columns 0 and 2 is nonzero
at $1/15$, so these vectors span the deleted coordinates except
at finitely many points, where positivity follows by continuity.

\subsection{Selecting the dominant component}\label{sec:dominant}
For two sources set $R_t=|\Real\gamma_t|$ and $I_t=|\Imag\gamma_t|$,
with primes for $\gamma'_t$. Write $V=R_1R_2+I_1I_2>0$ and
\[
 \zeta=\frac{2\sqrt{R_1R_2 I_1I_2}}{V},\qquad
 \delta=\delta_1+\delta_2,\qquad L_0=\sqrt{2-4\zeta V}+10\delta/9 .
\]
Comparable contributions from the two components give $\zeta$
near one. The following Gram bound excludes this at high visibility
and also controls the recovery error in Sec.~\ref{sec:local}. For
$.878\le n\le\nu$, $p=(3n^2-1)/2$ and $1/2\le\tau\le2$,
\begin{equation}
 p^2+2\tau(np-V-13\delta/9)-\tau^2(1-\delta+3\delta^2/4-n^2)
 \le1-\zeta V+\tfrac{40L_0-1}{36}\delta .
 \label{eq:arcgram}
\end{equation}

At one source use the reflection dilation.
The identity $z_i-z_j=\tr K_i\Omega K_j[K_k,\Omega]$ and
$\F{[K_k,\Omega]}^2=2\delta_k$ give
$\EE_i|z_i-\gamma'|^2\le2\bar\delta/3$. For
$z'_i=(z_i+z_j)/2$ the variance is at most $\bar\delta/6$.
Let $c_{jk}$ be the squared norm of the projection of $\Omega K_j$
onto the $+1$ eigenspace of conjugation by $K_k$, and
$p_{jk}=2c_{jk}-1$. The inner products of $K_i\Omega$ with
$\Omega K_jK_k$ and $K_k\Omega K_j$ are $z_i$ and $\bar z_j$.
Projecting their half sum and half difference gives
\[
 (\Real z'_i)^2\le c_{jk}c_{ik},\quad
 (\Imag z'_i)^2\le(1-c_{jk})(1-c_{ik}),\quad
 (p_{jk}^2+p_{ik}^2)/2\le1-4|\Real z'_i\Imag z'_i|.
\]
Using $K_jK_k=C_i^++\ii C_i^-$ from Sec.~\ref{sec:readouts}, write
$p_i=\F{\W(C_i^+)}^2-\F{\W(C_i^-)}^2$ and
$l_i=\langle\W(C_i^+),\W(C_i^-)\rangle$.
The two squared norms sum to at most one. Since
$p_i+2\ii l_i-p_{jk}=\tr([\Omega,K_j]K_k\Omega K_jK_k)$
has real part $\tr\big[([\Omega,K_j]K_k)^2\big]/2$,
$|p_i-p_{jk}|\le\delta_j$, $|l_i|\le\sqrt{\delta_j/2}$.
The covariance of the two coordinates of $z'_i$ is at most
$\bar\delta/12$ in modulus. Consequently
$\EE_i p_i^2\le1-4|\Real\gamma'\Imag\gamma'|+7\bar\delta/3$.

On the pair set $E_i=-K_{1i}\otimes K_{2i}$, $\W=\W_1\otimes\W_2$,
$\mathcal U_i=\W(E_i)$, $\mathcal V_i=\W(\{E_j,E_k\}/2)$ and
$\mathcal G_i=\W(-T_i)$. Use the mean inner product over axes.
Dilating the POVM with labels $-t$ gives commuting reflections
$M_i$ of even parity. On the canonical purification $\Psi$,
$9\nu^2\le\norm{\sum_i(M_i\otimes E_i\T)\Psi}^2
=3+6\langle\mathcal G,\mathcal V\rangle$.
Thus $\langle\mathcal G,\mathcal V\rangle\ge p$ and
$\norm{\mathcal V+\tau\mathcal U}^2\ge(p+\tau n)^2$.
Independence gives
\begin{align*}
 \norm{\mathcal U}^2&\le\min(1-\max_t\delta_t,1-\delta+3\delta^2/4),\\
 \langle\mathcal U,\mathcal V\rangle
 &=-\Real\EE_i(z_{1i}z_{2i})\le R'_1R'_2+I'_1I'_2+\delta/3,\\
 \norm{\mathcal V}^2
 &\le\tfrac12+\tfrac14\sum_t\EE_i p_{ti}^2+\sqrt{\delta_1\delta_2}
 \le1-R'_1I'_1-R'_2I'_2+13\delta/12 .
\end{align*}
The last line expands $\mathcal V_i$ as the difference of the
two products of weighted $C_i^+$ and $C_i^-$, bounding the cross term
by $2\EE_i|l_{1i}l_{2i}|$.
To return to the original weights, set
$\Phi_\tau=2\tau V-R_1I_1-R_2I_2\le(2\tau-\zeta)V$.
At either source the squared gradient norm of $\Phi_{1/2}$ is
$(R_1-I_2)^2+(R_2-I_1)^2\le2-4\zeta V$ by the diamond and
the arithmetic and geometric mean inequality. Along the segment
to the primed coordinates the gradient norm increases by at most
$10\delta/9$ by Eq.~\eqref{eq:S_losses}. Both coordinate pairs
stay in the unit disk, so
$\Phi'_\tau\le(2\tau-\zeta)V+(L_0+2\tau-1)10\delta/9$.
Substitution proves Eq.~\eqref{eq:arcgram}.

\subt{The more accurate edge}
For $\nu\ge n_*=(1+\sqrt{2/3})/2$ the two bounds on
$\nu^2\le\norm{\mathcal U}^2$ successively give $\delta<.351$
and $\delta<.21$. The path tangent at $n_*$ and the diamond give
\[
 .45889+4\delta/3-\delta^2\le\Gamma\le V
 \le (1-4\delta/9)^2/(1+\zeta).
\]
Bounding the deficit at each source axis by axis gives
$d_{12}\ge(8/9)\delta(1-3\delta/4)$. If $\zeta\ge7/8$ then
$\delta<.043$, $L_0<1$ and $(1-\zeta)V\le1/15$.
At $\tau=1/2$ the preceding norm estimates would imply
\[
 (.73737+.908248/2)^2
 \le 1+1/15+(79/36+1/3)\delta+(1-\delta+3\delta^2/4)/4,
\]
which fails even at $.043$. Thus $\zeta<7/8$.
If different components dominated at the two sources (including a tie),
$V\le1/2$ and $|\Xi|\ge|R_1I_2-I_1R_2|\ge|R_1R_2-I_1I_2|$.
The plane $\Gamma\ge6\nu-5.0184+|\Xi|/2>.43+|\Xi|/2$
would give $|R_1R_2-I_1I_2|/V<.28$, contradicting $\zeta<7/8$.
Thus the same component strictly dominates at both ends. Its signs
are opposite for real parts and equal for imaginary parts since
$\Gamma>0$. If the product of the two ratios of smaller to larger
component is $d^2$, then $\zeta=2d/(1+d^2)<7/8$ gives $d^2<.35$.

\subsection{Excluding the real branch}\label{sec:realbranch}
Order the path so that $a=E_{12}\le a'=E_{23}$. Suppose the
real part dominates at source 2.

\subt{Near a perfect path}
For $A\le.028$ take $U_i=\W(K_i)$ at source 2 and write $\delta=\sum_i\delta_i$.
For each outer source $t\in\{1,3\}$ set
\[
 p_{ti}=\mathsf T_{t2}(i)U_i,\quad \epsilon_{ti}=1-\norm{p_{ti}}^2,\qquad
 \epsilon_t=\sum_i \epsilon_{ti},\quad m=(\epsilon_1+\epsilon_3)/2 .
\]
Then $\delta\le\min_t \epsilon_t\le m\le2A\le.056$.
Join the comparison with smaller $\epsilon_t$ to its conjugate
through the purification of $\omega_t$. The coordinatewise product
of their outcomes has even parity and correlations $\norm{p_{ti}}^2$
by Eq.~(17). Reverse all three signs of the product and exchange the
input signs in the conjugate copy. This preserves the correlations
and gives odd parity, $\Gamma=|\gamma_2|^2$, and deficit
$\EE_i(1-\mu_i^2)\ge8(2-\delta)\delta/27$.
The first plane in Eq.~\eqref{eq:fixedplanes} gives
$1-|\gamma_2|^2\le2.05m-4(2-\delta)\delta/9$.

Set $\chi=\operatorname{sign}\Real\gamma_2$,
$V_i=\chi\W(C_i^+)$, $s_i=1-\langle U_i,V_i\rangle$, $s=\EE_i s_i$.
For $f(t)=(1-\sqrt{1-2t})/2$ the diamond implies
$1-|\Real\gamma_2|\le f(1-|\gamma_2|^2)$ since $|\Real\gamma_2|>1/2$.
Using $f'\ge1/2$ and Eq.~\eqref{eq:S_losses} gives
$s\le f(2.05m)\le1.092m$. Moreover
\[
 (s_i-s_j)^2\le2\delta_k(s_i+s_j-\delta_k/2).
\]
Indeed in $\Real\tr K_i\Omega K_j[K_k,\Omega]$ subtract
$\chi\{K_k,\Omega\}/2$ from $K_i\Omega K_j$. This leaves the real part
unchanged and the squared norm of the difference is at most
$s_i+s_j-\delta_k/2$ by expansion.
Transfer the POVM of parity $\chi$ from Sec.~\ref{sec:readouts}
to both outer sources. Its moments $(K_i+\chi C_i^+)/2$ give
$g_{ti}=\mathsf T_{t2}(i)(U_i+V_i)/2$ at source $t$.
Both transferred POVMs have parity $-\chi$. Combining them with
the closing comparison on the purified endpoints gives an odd
product, hence $\sum_i\langle t_i,g_{1i}\otimes g_{3i}\rangle\le1$
for the closing moment vectors $t_i$.
Set $a_i=(s_i-\delta_i)/(1-\delta_i)$, $h_i=1-(1-a_i/2)^2$.
Projection along $U_i$ gives $g_{ti}=(1-a_i/2)p_{ti}+w_{ti}$ with
\[
 \norm{w_{ti}}\le
 \frac{\sqrt{(\epsilon_{ti}-\delta_i)(2s_i-\delta_i-s_i^2)}}{2(1-\delta_i)},
 \qquad
 \sum_{t,i}\norm{w_{ti}}\le
 \frac{\sqrt{(m-\delta)(6s-\delta)}}{1-\delta}\le2.56m-1.33\delta.
\]
The last inequality uses the tangent of $\sqrt{(1-y)(6.552-y)}$
at $y=0$, $y=\delta/m$, with the zero case by continuity.
Both projected and transferred vectors have norm at most one.
Write $z_i=\langle t_i,p_{1i}\otimes p_{3i}\rangle$ and order
$h_1=\min_i h_i$. Substitution and $z_i\le1$ give
\[
 (1-h_1)(\textstyle\sum_i z_i-1)
 \le\sum_i h_i-2h_1+2.56m-1.33\delta .
\]
Here $a_1=\min_i a_i$, $h_1\le a_1\le s/(1-\delta)-\delta/3\le1.092m$.
Put $v=\delta-\delta_1$, $x=s-s_1$. The difference bound gives
$9x^2\le2v(4s-x-v/2)$, hence $x\le\sqrt{8sv}/3-v/9$.
Using $h_i-s_i+\delta_i=\delta_i a_i-a_i^2/4\le\delta_i^2$ and
$s_1\ge\delta_1/2$ when $a_1<0$ yields
\[
 \sum_i h_i-2h_1\le s+2x+\delta-2v+\delta^2+s^2/[4(1-\delta)^2].
\]
Completing the square in $\sqrt v$ bounds the preceding numerator by
$1.357s+2.579m$, giving $\sum_i z_i-1\le2.163(\epsilon_1+\epsilon_3)$.
Finally $u+v\le1+uv$ for correlations at most one and Cauchy--Schwarz
give
\[
 6-2A+\lambda(1+2r)\le3+\sqrt{3\sum_i\norm{p_{1i}\otimes p_{3i}
       +\lambda t_i}^2}
 \le3+\sqrt{9L_\lambda^2+3[4.326\lambda-(1-A)](\epsilon_1+\epsilon_3)}.
\]
Here $\sum_i\epsilon_{1i}\epsilon_{3i}\le A(\epsilon_1+\epsilon_3)$.
For the tangent at $0<A\le.028$ we have $(1-A)/(2\lambda)>2.163$.
The coefficient of $\epsilon_1+\epsilon_3$ is therefore negative,
giving $r\le R(A)$. At $A=0$ take $\lambda\downarrow0$.

\subt{The rest of the arc}
For $A\ge.028$ put $P=1-am(a)$ and $p=1-a'm(a')$, where
$m(u)=4.089$ for $u<6/227$ and $m(u)=(1-\Gamma_0(u))/u$ otherwise.
Equations~\eqref{eq:fixedplanes} and \eqref{eq:pairtang} imply
$\Gamma_{12}\ge P$, $\Gamma_{23}\ge p$, $\Gamma_{31}>-\Gamma_0(A)$ if
$r>R(A)$. Substitution of the rational parameter $z$ gives
\[
 m=\frac{4(z+1)^2(2z^2-4z+3)}{3(1+2z^2)^2},\qquad
 m'=\frac{2(z+1)(10z^2-16z+1)}{9z(1+2z^2)} .
\]
Thus $3.63\le m\le4.089$ and $m(u)-m(A)\le2.31(A-u)$ for
$u\le A$, including the join at $6/227$ for $A\ge.028$.
In particular $Pp-\Gamma_0(A)\ge(3.63^2-4.62)aa'$.

On the real branch choose the overall sign so that
$\gamma_2=u+\ii v$, $\gamma_1=-x+\ii s$, $\gamma_3=-y+\ii t$,
$x,u>0$. Then $\Gamma_{12}=xu+sv\ge P$, $\Gamma_{23}=uy+vt\ge p$
and $|\Xi_{23}|=|ut-vy|\le2a'$. Put $B=-\Gamma_{31}$. Factoring gives
\[
 B+\ii\Xi_{31}=(x+\ii s)(y+\ii t)
  =(\xi+\ii\eta)(\Gamma_{23}-\ii\Xi_{23}),\qquad
 \xi+\ii\eta=(x+\ii s)/(u-\ii v).
\]
The closing comparison requires both $B<\Gamma_0(A)$ and
$B+.6|\Xi_{31}|<C(A)=3.53-4.25q(A)$. Set
$X=|s|/x$, $Y=|v|/u$, $z=(1-XY)/(1+XY)$,
$R_0=\min(1,(1-P)/P)$ and $J=\Gamma_{12}/(u^2+v^2)$.
The diamond gives $(X+Y)/(1+XY)\le R_0$. Since $XY<.35$,
$z\ge\max(.47,\sqrt{1-R_0^2})$ and $u^2+v^2\le(1+z^2)/2$.
Division gives $\xi\ge Jz$, $|\eta|\le JR_0$, with $\xi\ge J$
if $sv<0$.

For $a\le.04$, $z\ge.98$ and $1-z\le12.1a^2$. Thus
$P(zp-2R_0a')-(1+z^2)\Gamma_0(A)/2\ge z[Pp-\Gamma_0(A)]-2(1-P)a'-(1-z)^2/2\ge0$,
which gives $B\ge\Gamma_0(A)$. For $a\ge.04$ split at $|\eta|=.6\xi$.
Below this slope put $Z=\max(.857,\sqrt{1-R_0^2})$. For $sv\ge0$
we have $z\ge1/\sqrt{1+.6^2}$, and for $sv<0$ use $\xi\ge J$.
Above it $R_0\ge.514$ and we take $Z=\max(.47,\sqrt{1-R_0^2})$.
The two contradictions, respectively, are
\[
 B\ge\frac{2PZ}{1+Z^2}\big[p-2a'\min(.6,R_0/Z)\big]>\Gamma_0(A),\qquad
 B+.6|\Xi_{31}|\ge\frac{2P}{1+Z^2}
 [Z(p+1.2a')-R_0(2a'-.6p)_+]>C(A).
\]
The second follows by replacing $|\Xi_{31}|$ by $\operatorname{sign}(\eta)\Xi_{31}$.
For $.04\le a\le A/2$ and $A\le.2753$ rational bisection gives
959 boxes. On each, take the largest $a,a'$ for lower bounds on
$P,p,p+1.2a'$ and the smallest $A$ for upper bounds on
$\Gamma_0,C$, rounding square roots outwards. Both contradictions
hold throughout. Thus $r>R(A)$ selects a common imaginary sign
$h$ on the more accurate path edge.

\section{The jump, error concentration and recovery}\label{sec:S4}

\subsection{From decoding to recovery}\label{sec:decoder}
Let $\pi_{k,s}(h)=(I+sP_k(h))/2$. Choose a decoder $\mathcal D$
attaining $F(h)$ and a recovery channel $\Lambda$ attaining $D$.
Conjugating the Kraus operators of $\mathcal D\circ\Lambda$ gives
$X\mapsto[\mathcal D(\Lambda(X\T))]\T$. Since
$\pi_{k,s}(-h)=\pi_{k,s}(h)\T$, the loss in target overlap is at
most $d_{k,s}(\Lambda)$ by trace distance contractivity. Averaging
and exchanging $h$ and $-h$ proves the first bound in
\begin{equation}
 |H(h)|\le D\le D^\infty\le\tfrac13,\qquad H(h)=F(h)-F(-h).
 \label{eq:S_fidelity_cost}
\end{equation}
For the upper bound choose $k$ uniformly, measure
$(I\pm K_k\T)/2$ on the transposed state and prepare $\rho(k,\pm)$.
This restores the average state since $\tr(\omega K_k)=0$.
Let $v_k$ be the vectors of Eq.~(17) before padding and
$B=\EE_k v_kv_k\T$. Then $\tr(K_k\Delta_i)=v_i\cdot v_k$.
By H\"older's inequality $\norm{\W_\omega(X)}_1\le\F X$, so
\[
 2d_{i,s}\le\norm{(I-B)v_i}
 \le \norm{v_i}\left(1-\tfrac13\norm{v_i}^2\right)\le\tfrac23.
\]
Indeed $(I-B)v_i=[(1-\norm{v_i}^2/3)I-\sum_{k\ne i}v_kv_k\T/3]v_i$,
and the bracket lies between zero and $(1-\norm{v_i}^2/3)I$.

\subt{The perfect path}
For $A=0$ and $r>0$, Lemma~2 gives
$\rho(k,s)=\pi_{k,s}(h)\otimes\tau$ in a local basis.
Appending $\tau\T$ and tracing out the output ancilla reduces
recovery to a qubit channel. Appending $\tau$ after qubit recovery
preserves trace distance. The six states have second moment
\[
 \EE_{k,s}\pi_{k,s}(h)^{\otimes2}
 =\tfrac14 I\otimes I+\tfrac1{12}\sum_k P_k(h)\otimes P_k(h)
 =\tfrac13\Pi_{\mathrm{sym}} .
\]
For a channel with Choi matrix $J$ of trace two, the mean target
overlap is $\tr(J\Pi_{\mathrm{sym}})/3\le2/3$. Testing the target
projectors gives $D\ge1/3$. The channel
$\Lambda(X)=[\tr(X)I+X\T]/3$ has $J=2\Pi_{\mathrm{sym}}/3$ and
error $1/3$ on every pure qubit input~\cite{buscemi2003}.

\subsection{The fidelity gap on one edge}\label{sec:oneedge}
Consider a single comparison of error $u\le.10$. If the imaginary
parts of both cubic moments dominate with the same sign $h$, then
each endpoint satisfies
\[
 H(h)\ge G(u)\qquad\Longleftrightarrow\qquad x-y\ge c-q .
\]
Here $c,q$ are evaluated at $u$. For a source $J$ write
$B_J=h\Imag\gamma_J$ and $R_J=|\Real\gamma_J|$.

\subt{A tangent for the two decoders}
At the chosen source write $B,R_0$ for $B_J,R_J$.
The slack in Eq.~\eqref{eq:readellipse} sharpens the tangent
bound for the decoder with target $-h$,
\begin{equation}
 \Gamma_0+N(q-y)-B+\eta d
 \ge6\alpha(\lambda-s)(1-\alpha x-\beta y),\qquad
 (s,\eta)=
 \begin{cases}
 (.8\lambda-.144,1.224 s_0),&1/6\le\lambda\le1/2,\\
 (.55+\lambda/4,1.22 s_0),&4/5\le\lambda\le1 .
 \end{cases}
 \label{eq:jointtangent}
\end{equation}
Both values of $\eta$ are below $3/2$ since $s_0\le\sqrt{3/2}$.
Dilate the observables $O_i$ of the optimal decoder for $-h$ to a
Pauli frame and extend the average state by zero. Put
$Z_i=K_i\otimes P_i(h)/\alpha$, $G_i=O_i\otimes P_i(h)$,
$A_0=(\omega\otimes I/2)^{1/6}$ and $P=\alpha^{-2}$. Then
$Z_i^2=PI$ and the $G_i$ are commuting reflections of even parity.

Let $\{N_t\}$ be a POVM indexed by the four odd sign triples, with
$R_i=\sum_t t_iN_t$. By the rotation argument for Eq.~(19),
$\tr_2[(I\otimes P_i(h))R_i]/2$ are the observables of a decoder
for $h$ with score $x_R=\alpha\EE_i\tr A_0^3 Z_i A_0^3 R_i$.

In the two tangent tables letters $1,\ldots,7$ denote
$(Z_i,A_0,G_i)$ in that order. A block with coefficient matrix
$H$ and noncommutative polynomials $U_a$ gives
$P_H=\sum H_{ab}U_a^\dagger U_b$.
Average over the six axis permutations. In blocks of type 8
replace $Z_i,G_i$ by $-t_iZ_i,-t_iG_i$. The sum of the averaged
type 8 blocks $P_H$ divided by $4\rho$, with $\rho=2P^2(\lambda-s)$,
defines $N_t\succeq0$. Summing over $t$ retains only words whose
labels sum to zero in $\mathbb Z_2^2$ (the axes are its three
nonzero elements). Their permutation average is $\rho I$ before
normalization, so $\sum_tN_t=I$.

Replace $x$ by $x_R$ and multiply the gap in Eq.~\eqref{eq:jointtangent}
by $P^2/\alpha^3$. The two tables express it as Gram forms on
$U_a$ and $A_0^{3/2}U_a A_0^{3/2}$ (types 0 and 3) plus nonnegative
multiples of $P-9m_{42}+8m_{33}$ and $m_{42}-m_{33}$, with
$m_{ab}=\EE_i\tr A_0^a Z_i A_0^b Z_i$. Both are nonnegative by
Eq.~\eqref{eq:S_spectral}. Here $d=1-m_{42}/P$,
$y=\alpha\EE_i\tr A_0^3Z_i A_0^3G_i$ and the symmetrized cubic
moment of $A_0Z_i A_0$ is $-B/\alpha^3$. Inserting $A_0^3Z_iA_0^3$
before each word of nonzero label $i$ gives the $x_R$ term, with
a minus sign from $-t$. The kernel and compression argument of
Sec.~\ref{sec:readouts} applies with Bernstein degrees 10 and 9.
Finally $x\ge x_R$ proves Eq.~\eqref{eq:jointtangent}.

\subt{Small errors}
For $u\le.028$ label the sources $X,Y$ and consider the decoder at $X$.
At $Y$ set $U_i=\W(K_i)$, $V_i=h\W(C_i^-)$ and $B_i=\W(C_i^+)$.
Let $T_i=\mathsf T_{XY}(i)$ act from $Y$ to $X$, and let $v_i$ be
the vector at $X$ in Eq.~(17). Here we sum inner products and
squared norms over axes. Define
\[
 \begin{gathered}
 p_i=T_iU_i,\quad q_i=T_i V_i,\quad z_i=T_i B_i,\quad
 w_i=p_i-q_i,\quad L^2=\norm w^2+\norm z^2,\\
 \epsilon_i=1-\norm{p_i}^2,\quad \epsilon=\sum_i \epsilon_i,\quad
 \delta=\sum_i(1-\norm{U_i}^2)=\sum_i\delta_i .
 \end{gathered}
\]
Then $\delta\le \epsilon\le4u$, $\langle v,p\rangle=3c$ and
$\norm{v-p}^2\le4u-\epsilon$.

Join the comparison and its conjugate at $X$ as in Sec.~\ref{sec:S3}.
Let $M_i$ be the commuting reflections for the even product of the
outcomes and $A_i=K_i\T\otimes\overline{K_i\T}$ the reference
reflections. On the purification $\Psi$ put $e_i=(A_i M_i-I)\Psi$.
Then $\norm{e_i}^2=2\epsilon_i$ and
$\Real\langle A_jM_j\Psi,A_kM_k\Psi\rangle=\norm{q_i}^2+\norm{z_i}^2$,
since $M_jM_k=M_i$ and the effective vector for $K_kK_j$ is
$z_i-\ii hq_i$. For $c_i'=(\epsilon-\Real\langle e_j,e_k\rangle)/2$,
\[
 1-\langle p_i,q_i\rangle=c_i'+(\norm{w_i}^2+\norm{z_i}^2)/2,
 \qquad \sum c_i'\le2\epsilon-\epsilon^2/4,\qquad \sum(c_i')^2\le19\epsilon^2/12 .
\]
The last two inequalities use $\Real\langle\Psi,\sum e_i\rangle=-\epsilon$
and $\sum_{j<k}4\epsilon_j\epsilon_k\le4\epsilon^2/3$.
For $\F T,\norm U,\norm V\le1$, pad $U$ to unit length and project
along it. With $a=1-\langle U,V\rangle$ this gives
$\norm{T(U-V)-aTU}^2\le(1-\norm{TU}^2)(2a-a^2)$, hence
$\norm{T(U-V)}\le1-\langle TU,TV\rangle$ by completing the square.
It follows that
\begin{equation}
 \tau=\langle p,w\rangle\le \epsilon-\epsilon^2/4+L^2/2,\qquad
 \norm w\le\sqrt{19/12}\,\epsilon+L^2/2 .
 \label{eq:wsmall}
\end{equation}

The conjugate comparison gives $k=1-h\Imag\gamma_Y
\le f(2.05\epsilon)-2(2-\delta)\delta/9$ with $f$ from Sec.~\ref{sec:S3}.
Write $f_i=1+\ii h\tr \Omega K_i \Omega K_jK_k=s_i+\ii r_i$.
Then $s=\EE_i s_i\le k+10\delta/27$ and
$|\EE_i f_i|\le\sqrt2 k+10\delta/27$.
The previous difference estimate holds for $|f_i-f_j|^2$ by
subtracting $\ii h\{K_k,\Omega\}/2$ in the commutator trace.
Hence $\sum_i|f_i-\EE_j f_j|^2\le2\delta s$ and
$\max s_i\le s+\sqrt{4\delta s/3}$. Project $T_i$ along $U_i$ in
both $w_i,z_i$. The parallel numerators have squared sum
$\sum_i[(s_i-\delta_i)^2+r_i^2]\le\sum_i |f_i|^2$ since
$s_i\ge\delta_i/2$. The perpendicular part uses
$\norm{U_i-V_i}^2+\norm{B_i}^2\le2s_i-\delta_i$. Thus
\begin{equation}
 (1-\delta)L\le
 \sqrt{3(\sqrt2 k+10\delta/27)^2+2\delta s}
 +\sqrt{2(\epsilon-\delta)(s+\sqrt{4\delta s/3})}.
 \label{eq:Lsmall}
\end{equation}

Transfer the decoder with observables $(K_i+hC_i^-)/2$ from $Y$
to $X$ using Sec.~\ref{sec:readouts}. This gives $x\ge c-J/6$ for
$J=\langle v,w\rangle\le J_+=\tau+\sqrt{4u-\epsilon}\norm w$
by the nonnegative upper bounds in Eq.~\eqref{eq:wsmall}.
The vector $o$ representing the optimal decoder for $-h$ at $X$
satisfies $\langle p-w/2,o\rangle\le1$. If $x-y<c-q$ then
$y>q-J/6$. The closing plane at $.028$ gives
$1-B_X>1-\Gamma_0(.028)+N(.028)[q-q(.028)-J/6]$.
The original comparison gives
$1-B_X+(2B_X-1)k+4\delta/9\le4.1u$ by the diamond and the
first plane of Eq.~\eqref{eq:fixedplanes}. As $2B_X-1\ge.77$,
\[
 .77k\le4.1u-1+.885568+1.368(.508428-q+J_+/6)-4\delta/9 .
\]
Expanding $\norm{v-\alpha p-\beta o}^2$ and completing the square
against $\beta w$ gives
\[
 6\beta(x-y-c+q)\ge
 \alpha^2 \epsilon-\beta[\alpha\tau+s_0\sqrt3\norm w+\beta\norm w^2/4].
\]
For $u=0$ use Eq.~\eqref{eq:readellipse}. For $\epsilon=0$,
Eqs.~\eqref{eq:wsmall} and \eqref{eq:Lsmall} give $w=0$.
Otherwise these bounds put the bracket divided by $\epsilon$
strictly below $\alpha^2/\beta$. Partition $u$ at
$0,.014,.020,.024,.026,.028$ and cover $\epsilon\in[0,4u]$ and
$\delta/\epsilon\in[0,1]$ by intervals of widths $1/250$ and $1/40$.
Starting with the conjugate bound, alternate the two bounds on
$k/\epsilon$ with that on $L^2/(2\epsilon)$ eight times, skipping
division by zero lower endpoints. Outward integer square roots
give upper bounds $(4.920,4.206,3.995,3.968,4.017)$ against lower
bounds $(6.143,5.000,4.488,4.277,4.089)$.

\subt{Optimizing the second source}
For $.028\le u\le.10$ fix source $U$ and the measurement.
Maximize the visibility over a density operator $\sigma$ at
$V$ and three difference operators in $[-\sigma,\sigma]$.
Allowing arbitrary traces relaxes the optimization while
preserving the moment bounds for contractions. Compactness
gives a maximum $c'\ge c$.
At an optimum put
\[
 Q_i=\tr_U[T_i(\Delta_{Ui}\otimes I)],\quad
 A_i=\sqrt\sigma Q_i\sqrt\sigma,\quad W_i=|A_i|,\quad K_i=\operatorname{sign}A_i
\]
with sign $+1$ at zero. The differences $\sqrt\sigma K_i\sqrt\sigma$
are optimal, so $\sum_i\tr W_i=3c'$. In fact
$\sum_i W_i=3c'\sigma$. Vary the inner factors $I,K_i$ to
$(I+tZ)^2,(I+tZ)K_i(I+tZ)$ and normalize by the new trace.
Stationarity gives $\tr[Z(\sum_i W_i-3c'\sigma)]=0$ for every
Hermitian $Z$.
Write $B=h\Imag\gamma_U$, $R_0=|\Real\gamma_U|$, $b'=B-R_0$,
$k=1-h\Imag\gamma_V$, $L=|\Real\gamma_V|$
and $d=d_V$. Since $\Gamma\ge\Gamma_0+1.5d_{UV}>.599$,
the imaginary part at $V$ also dominates with sign $h$. Thus
$\Gamma_0+1.5d_{UV}\le\Gamma\le B(1-k)+R_0L\le B-b'k$.
The decoder for $-h$ gives $B\le\Gamma_0+N(q-y)$, so $y\le q<.65$.
For $G_i=P_i(h)\T$ the following inequalities hold.
\[
 \sigma\pm A_i\succeq0,\quad
 .933\sigma\preceq\EE_i W_i\preceq\sigma,\quad
 \sum_i A_i\otimes G_i\succeq-3(.65)\sigma\otimes I,\quad
 \sum_i s_i A_i\succeq-3(.801)\sigma\quad(s_i=\pm1).
\]
Indeed the transfer argument works for any completely positive
$\Phi$ on the spin after division by $\tr\Phi(I)$. Evaluating the
third inequality on a vector $\xi$ amounts to taking
$\Phi(H)=V_\xi H V_\xi^\dagger$ with $V_\xi$ obtained by reshaping
$(\sqrt\sigma\otimes I)\xi$, and testing the frame $-P_i(h)$.
For the last inequality take the pure state at $V$ proportional
to $\sqrt\sigma\,\xi$ and the deterministic signs $-s_i$.
Then $|\Xi|=B$ and Eq.~\eqref{eq:fixedplanes} bounds its visibility
by $1-B/3<.801$.

These constraints yield a decoder with observables $L_i$ satisfying
\begin{equation}
 2.3(c-x)\le2.3(c'-\EE_i\tr A_iL_i)\le k-.155L+1.5d .
 \label{eq:weightedpartner}
\end{equation}
For the second inequality the weighted Gram identity in
\texttt{viangle15} uses
$E_i=K_i\otimes G_i$, $A_0=(\sigma\otimes I/2)^{1/6}$,
$S=A_0^6$, $\widehat W_i=W_i\otimes I/2$ and $Z_i=\widehat W_iE_i$.
The letters are $E_1,E_2,E_3,A_0$. Multiply a row of phase index
$\ell$ by $(\ii\operatorname{sign}\pi)^\ell$ under permutation $\pi$.
Use type 8 as above with even $t$ itself and $\rho=2.3/3$.
The neutral sum is $\rho I$. The nonzero labels give
$2.3\EE_i\tr A_iL_i$ by inserting $Z_i$ in the trace, where
$L_i=\tr_2[(I\otimes G_i)\sum_t t_iN_t]/2$. Pauli rotations by
the even signs give Choi positivity.

The remaining blocks are Gram forms on $A_0^{s/2}U_a A_0^{r/2}$
for type $(r,s)$ (type 0 means $(0,0)$), the two spectral terms
above with $P=1$, and traces of $P_H$ with the positive weights
$S+Z_1$, $\sum_i\widehat W_i-3(.933)S$, $3S-\sum_i\widehat W_i$, $3(.65)S+\sum Z_i$.
For the block marked \texttt{cl}, introduce a second Pauli frame
$J_1J_2J_3=\ii I$, $J_0=I$, with normalized spin trace.
The weights $Y_\pm=3(.801)S\otimes I\pm\sum_i Z_i\otimes J_i$
are positive by simultaneous diagonalization of $G_i\otimes J_i$.
For a word $p$ of label $j$, take $V_p=\ii^{[j\ne0]}E_p\otimes J_j$.
Use the real block representation of
$(M^++\overline{M^-})/2$, $M^\pm_{pq}=\tr(Y_\pm V_p^\dagger V_q)$,
the prefix bit selecting its real or imaginary coordinate.
Expanding the positive terms and subtracting the decoder terms
with nonzero labels gives $k+1.5d-2.3c'-.155J_*$, where
$J_*=\EE_\pi\operatorname{sign}(\pi)\Imag\tr
 A_0^2E_{\pi(1)} A_0^2E_{\pi(2)} A_0^2E_{\pi(3)}
=-h\Real\gamma_V$. Conjugating the phases reverses
$J_*$, giving the absolute value in Eq.~\eqref{eq:weightedpartner}.

If $x-y<c-q$, put $p=c-x>q-y\ge0$. The first row of
Eq.~\eqref{eq:jointtangent} gives $B-\Gamma_0<sMp+\eta d_U$.
With $Q_0=sM/2.3<.586$ and $d_U\le1-c^2<.13$,
$1.5d_{UV}-\eta d_U\ge.915d\ge1.5Q_0d$.
It follows that $(B-Q_0)k<(R_0-.155Q_0)L$.
Hence $b'<.845Q_0<.496$, $R_0>.103$, and $k<.31$ since
$b'\ge2B-1\ge2\Gamma_0-1+2b'k$.
The additional plane $(m,a,\theta,\eta)=(2.04,1.9701,.52,0)$
in Eq.~\eqref{eq:fixedplanes}, applied to $y$, now gives
\[
 a>B+\theta R_0+mq-mp
 \ge(1+\theta)\Gamma_0+mq-\theta b'
 +[(1+\theta)b'-.845m/2.3]k .
\]
The discarded terms in $k-L$ and $d$ are nonnegative since $R_0>.103$.
As $(1+\theta)k<\theta$, replacing $b'$ by $.496$ lowers the bound
and leaves a positive coefficient of $k$. Dropping that term gives
a function decreasing in $u$ since $(1+\theta)N>m$. At $.10$ it
exceeds $1.52(.599)+2.04(.649)-.52(.496)>a$, a contradiction.

\subsection{A reference from a noisy comparison}\label{sec:noisy}
Label the path $XYZ$ with $YZ$ the more accurate edge. For $u=A$
and $w=2u_2/3$ the visibilities are $c+w$ and $1-w$. At either
end of $YZ$ we construct a decoder for $h$ with observables $L_i$
and contractions $K'_i$ such that
\begin{equation}
 \EE_i\norm{\sqrt\omega(1.8K_i-.8L_i-K'_i)\sqrt\omega}_1
 \le1.664w .
 \label{eq:refarc}
\end{equation}
The same contractions approximate $K_i+.8(K_i-L_i)$ on both
incident edges.

For reflections $E_i$ and $\Omega\succeq0$ with $\tr \Omega^2=1$,
use $\langle U,V\rangle_0=\tr(\Omega U^\dagger \Omega V)$, averaging
over the axes for triples. Let $C_i^E=\{E_j,E_k\}/2$,
$T=\EE_\pi E_{\pi(1)}E_{\pi(2)}E_{\pi(3)}$ and
\[
 \mathcal L=1-\langle E,C^E\rangle_0
       +.6(1-\norm{E}_0^2)+.41(1-\norm{C^E}_0^2)
       +\tfrac3{16}\norm{I-T}_0^2 .
\]
Each term is nonnegative. Write $\mathcal L_Y,\mathcal L_Z$ for
the local values with $E_i=K_i\otimes P_i(h)\T$,
$\Omega=\sqrt\omega\otimes I/\sqrt2$. For $\mathcal L_{YZ}$
use $E_i=-K_{Yi}\otimes K_{Zi}$ and
$\Omega=\sqrt{\omega_Y}\otimes\sqrt{\omega_Z}$. The estimates are
\begin{align}
 \EE_i\norm{\sqrt{\omega_Y}(1.8K_{Yi}-.8L_i-K'_i)\sqrt{\omega_Y}}_1
 &\le\tfrac{13}{60}\mathcal L_Y,\label{eq:localreference}\\
 \mathcal L_Y+\mathcal L_Z-1.43\mathcal L_Y\mathcal L_Z
 &\le\mathcal L_{YZ}\le\min\{7.68w,.04+7.14w\}.
 \label{eq:tensorref}
\end{align}

The table \texttt{support} proves Eq.~\eqref{eq:localreference}.
For each of its first three block families form
$\sum H_{ab}U_b U_a^\dagger$ from the noncommutative
polynomials $U_a$ in $E$.
Average the first family over all permutations and the others over
the two permutations taking axis 1 to $i$. Grouping by spin label
gives three positive operators,
\[
 \tfrac4{15}(I+\textstyle\sum_iL_i\otimes G_i),\qquad
 I-K'_i\otimes G_i,\qquad A_i\otimes I-
 (1.8K_{Yi}-.8L_i-K'_i)\otimes G_i,\qquad G_i=P_i(h)\T .
\]
The neutral parts are $4I/15,I,A_i\otimes I$. In the last two
families only label $i$ also occurs. Its two contributions sum to
three times that of the first family minus $1.8E_i$. Restricting
to both eigenspaces of $G_i$ gives the contraction and bounds the
difference by $\pm A_i$. Sandwich with $\sqrt{\omega_Y}$ and trace
against the positive and negative spectral projections of the
resulting difference.
The last two Gram families, on $E_u\Omega E_v$ and
$\sqrt{\Omega}E_v\sqrt{\Omega}$, sum to
$(13/60)\mathcal L_Y-\EE_i\tr\omega_Y A_i\ge0$.
For the two upper bounds in Eq.~\eqref{eq:tensorref} use the same
Gram vectors with the commuting reflections $M_i$ of the dilated
POVM of even parity as letters $9,10,11$ and $w=1-\langle E,M\rangle_0$.
The two tables \texttt{potential} and \texttt{potential2} each
give the corresponding difference as 12 positive blocks averaged
over axis permutations.

\subt{Factorization across independent sources}
For words $u,v$ whose labels sum to zero, put
$\phi(u,v)=\tr \Omega E_u \Omega E_v$ and $z(u,v)=1-\phi(u,v)$.
The spin product at one source is a scalar phase whose square is
$(-1)^{|u|+|v|}$. Independence therefore gives
\[
 \phi_{YZ}=\phi_Y\phi_Z,\qquad z_{YZ}=z_Y+z_Z-z_Yz_Z .
\]
To expand $\mathcal L=\sum b_{uv}\Real z(u,v)$, add the following
entries for each permutation $(i,j,k)$, summing the last column
also over the six permutations $\pi$ of $i,j,k$.
\[
\begin{array}{c|cccccc}
 (u,v)&(i,jk)&(i,i)&(jk,jk)&(jk,kj)&(\varnothing,ijk)&(ijk,\pi)\\ \hline
 b_{uv}&1/6&.6/6&.41/12&.41/12&1/16&-1/192
\end{array}
\]
The lower bound in Eq.~\eqref{eq:tensorref} is therefore positivity of
$1.43 \mathcal L_Y\mathcal L_Z-\sum b_{uv}\Real[z_Y(u,v)z_Z(u,v)]$.

The table \texttt{tensor} pairs local Gram matrices. Group words
by label and order them by length, then lexicographically. In each of
the first eight groups subtract the first vector from the others
and discard it. Use $E_u\Omega E_v$ for $|u|+|v|\le2$ in groups
0 to 3, and $\sqrt{\Omega}E_u\sqrt{\Omega}$ in groups 4 to 7
with $|u|\le3$ for label zero and $|u|\le2$ otherwise. Adjacent
repeated letters cancel. Using the same notation for words and their
operator products, set $U=E_jE_k$, $P=E_iE_jE_k$, $W=E_iE_j$
and $a_i=z(i,i)$ for each permutation.
Use the three further blocks
\[
 \begin{pmatrix}2a_i&b\\\bar b&2\Real z(U,U)\end{pmatrix},\qquad
 3\sum_i a_i-z(P,P^\dagger),\qquad
 \begin{pmatrix}2a_k&b'\\\bar b'&2\Real z(W,k)\end{pmatrix},
\]
where $-b=\tr(U\Omega U-\Omega)(E_i\Omega E_i-\Omega)$ and
$-b'=\tr(\Omega W-E_k\Omega)[E_k,\Omega]$.
The diagonal entries are the squared norms of the factors in
each trace. The scalar follows from $\F{[\Omega,P]}^2=2z(P,P^\dagger)$
by expanding the commutator. Negative block indices denote the
nonnegative coordinates $\Real z$. Each pairing contracts a positive
real matrix with the real part of a tensor product of two blocks,
possibly conjugating the second. Averaging the 328 pairings over
simultaneous permutations, exchange of sources and simultaneous
conjugation gives the stated coefficients on 57 real
coordinates per source, including the imaginary parts of both factors.

\subt{Selecting the smaller solution}
At one endpoint write $a=\bar\delta$, $k=1-h\Imag\gamma'$,
$c_-=1-\norm{\W(C^-)}^2$, $V=h\EE_i K_iC_i^-$. Jacobi's identity makes
$V$ Hermitian. The ordered projections of Sec.~\ref{sec:S3} give
$c_-+\norm{\W(C^+)}^2\le2k+a$, since
$|\Imag\gamma'|\le1-\sum_{j\ne k}c_{jk}/6$ and $|p_i-p_{jk}|\le\delta_j$.
Also
\[
 c_--\norm{\W(C^+)}^2=3a-\tfrac16\F{\sum_i(K_i\sqrt\omega K_i-\sqrt\omega)}^2
 \le3a .
\]
This follows by expanding the squared distances between
$K_j\sqrt\omega K_j$ and $K_k\sqrt\omega K_k$.
Thus $c_-\le k+2a$.
The difference $\tr\omega V-h\Imag\gamma'$ is the average of
$h\tr\big([\sqrt\omega,K_i][C_i^-,\sqrt\omega]\big)/2$.
Cauchy--Schwarz bounds it by $\sqrt3 a$ since the mean squared
commutator norms are $2a$ and at most $6a$, respectively.
As $\tr\omega V^2\le\EE_i\tr\omega (C_i^-)^2\le1-c_-+3a$,
\[
 \mathcal L_Y\le1.375k+.2225c_-+(.6+.375\sqrt3+.5625)a
 \le1.5975(1-B_Y)+4.54d_Y .
\]
If both $\mathcal L_Y,\mathcal L_Z\ge.699$, each $B\le.5625+2.844d$.
Cauchy--Schwarz on the two vectors in Eq.~(17) gives
$t=d_Y+d_Z\le2w<.184$. On this edge $\Gamma\ge.45889+1.5(t-.75t^2)$.
For $t\le.038$ the ratio bound gives
$\Gamma\le1.35(.5625+1.422t)^2$. For $t\ge.038$, $\Gamma>1/2$
and $B_Y,B_Z\ge\Gamma$, so the diamond and arithmetic and geometric
means on $1-d$ and $2B-1+d$ give
$\Gamma\le[(1-t/2)^2+(.125+3.344t)^2]/2$.
In both ranges the lower bound minus the upper bound is concave
and positive at the two endpoints, a contradiction.
Thus $\min(\mathcal L_Y,\mathcal L_Z)<.699$.
Since $\mathcal L_{YZ}<.699$ and $1.43(.699)<1$,
Eq.~\eqref{eq:tensorref} gives
$\max(\mathcal L_Y,\mathcal L_Z)\le\mathcal L_{YZ}$.
Now $(13/60)7.68=1.664$ proves Eq.~\eqref{eq:refarc}.

\subsection{Why the error concentrates}\label{sec:split}
On the path $XYZ$ take $u=A$, $w=2u_2/3$ and $\nu_{XZ}>q$.
For each source we prove $H_j(h)\ge G(A)+u_2/20$, or equivalently
\begin{equation}
 x-y\ge c-q+.15w,\qquad\text{strictly for }w>0 .
 \label{eq:excess}
\end{equation}
For $A\le.028$, $\Gamma>1/2$ on both path edges, so the bound
of Sec.~\ref{sec:oneedge} applies at each source on an incident edge
of minimum error. Now $u_j\le A-u_2$ and Eq.~\eqref{eq:readellipse}
give the claim. For $w=0$, Lemma~2 and Sec.~\ref{sec:S3} fix $h$
on the perfect edge. Its frame transfers to $X$ with score $c$,
so Eq.~\eqref{eq:readellipse} again suffices.

Suppose $A\ge.028$, $w>0$ and some source $U$ has
$x-y\le c-q+.15w$. Put $p=c-x+.15w$. Then $q-y\le p$ and
$0\le1-\alpha x-\beta y\le s_0p$, so $p\ge0$.
For $B=h\Imag\gamma_U$ the decoder for $-h$ gives
\[
 B\le\Gamma_0+Np,\qquad
 B\le\Gamma_0+M(.8p+.015w)+1.5d_U .
\]
For $\lambda\le.8$ the first implies the second. Otherwise use
Eq.~\eqref{eq:jointtangent} with $s\le.8$ to bound
$B-\Gamma_0-1.5d_U$ by $.8M(c-x)+1.8\lambda M(.15w)/(1+\lambda)$.

Choose a neighbor $V$ on $YZ$ with $\nu_{UV}\ge c+w$. Replace
$K_i$ at $V$ by $K'_i$ from Eq.~\eqref{eq:refarc} in the visibility
and denote the result by $\nu_{UV'}$. The decoder with observables
$L_i$ transfers to $U$ with score at most $x$. The remainder is
bounded by $1.664w$ since $\norm{\Delta_{Ui}}_1\le1$. Thus
\[
 \nu_{UV'}\ge1.8(c+w)-.8x-1.664w=c+.8p+.016w .
\]
If $B\ge R_0=|\Real\gamma_U|$, the diamond gives
$\Gamma_{UV'}\le B$, whereas Eq.~\eqref{eq:pairtang} gives
$\Gamma_{UV'}\ge\Gamma_0+M(.8p+.016w)+1.5d_U>B$.
This strict margin is the source of error concentration.

\subt{A dominant real part at the outer source}
It remains to treat $U=X$, $V=Y$ and $|B|\le R_0$. Indeed
$\Gamma_{XY}>0$ excludes a dominant imaginary part of the opposite
sign, and for $A<.12$ both path moments exceed $1/2$ by
Eq.~\eqref{eq:pairtang}. Thus $A\ge.12$, $\lambda\ge1/2$,
$j_0\le.4$, $N\le4.5$ and $c-q\le3(c-c_*)$ with $c_*=\sqrt{2/3}$.

At a source with dominant imaginary part of sign $h$, set
$t=|\Real\gamma|/(|\Real\gamma|+h\Imag\gamma)$.
For two such sources the diamond bounds $\Gamma-|\Xi|/2$ by
$1-t-t'+2tt'-|t-t'|/2$. At fixed $t$ its maximum occurs at
$t'=0$ or $t'=t$, so
\begin{equation}
 6\nu-5.0184\le \psi(t)=\max(1-1.5t,1-2t+2t^2).
 \label{eq:angular1}
\end{equation}
For a comparison of $X$ with such a source $V$, take $0\le\theta\le1$.
Whenever the left side is positive,
\begin{equation}
 \Gamma-\theta|\Xi|\le[1-(1-\theta)t]B+[(1+\theta)t-\theta]R_0.
 \label{eq:angular2}
\end{equation}
Indeed put $r_0=-\operatorname{sign}(\Real\gamma_X)\Real\gamma_V$
and $B_V=h\Imag\gamma_V$. Then $\Gamma=BB_V+R_0r_0$ and
$|\Xi|=|R_0B_V-Br_0|$. The left side is bounded by
$(B-\theta R_0)B_V+(R_0+\theta B)|r_0|$ since $R_0\ge|B|$.
Using $B_V+|r_0|\le1$ gives Eq.~\eqref{eq:angular2}, whose right
side increases with $t$.

For $w\le.02$, the same replacement on $YZ$ gives
$\nu_{Y'Z}\ge1-3.464w\ge.93072$. Thus $Y'$ has the same dominant
sign and its fraction satisfies $t'<.34$ by Eq.~\eqref{eq:angular1}.
Apply the endpoint plane $\theta=1/3$ to $XY'$ and to the decoder
for $-h$ at $X$. Eliminating $p$ with $B+R_0/3\le4.5(c_*-q+p)$ gives
\[
 -.12R_0\ge(.2-2t'/3)B+(4t'/3-.6)R_0
 \ge4.5[c-c_*-.8(c_*-q)]+.072w\ge-.15j_0+.072w .
\]
The first bound follows at $t'=0,.34$ and the last uses
$s_0^2=1.5-j_0^2/2$ and $s_0+\sqrt{1.5}>2.4$.
But $R_0\ge\Gamma_{XY}\ge\Gamma_0\ge1.42j_0$.

For $.02\le w\le.092$ the original fraction of $Y$ is at most
$T=5.6w-.019$. Up to $.077$, check $6(1-w)-5.0184>\psi(T)$ at
both ends and use convexity. Thereafter $t\ge T$ would force the
fraction of $Z$ below $.335$ by the product bound $.35$. In that
case the two-variable upper bound preceding Eq.~\eqref{eq:angular1}
is at most $1-1.5T+.335(2T-.5)<6(1-w)-5.0184$.

Set $m=44/9$, $a_0=2915/729$, $s=3.75/(.8m)$,
$c_0=.8164965$, $U=1-T/2$, $V=1.5T-.5$ and
$K=3.134+sa_0-(3.75+sm)c_0-.016smw$.
The path plane at $z=1/5$ and the opposite plane of slope $3.75$
give $R_0\ge m(c+.8p+.016w)-a_0$ and
$B+.6R_0\le3.134-3.75(q-p)$. Hence
\[
 B\le K+(s-.6)R_0+2.8125(c-c_0),\qquad
 0<4.75(c+w)-3.901\le UB+VR_0
\]
by Eq.~\eqref{eq:angular2} on $XY$. Since $B\le R_0$, this requires
$R_0>.12$. Up to $.68$ insert the first bound and drop $c-c_0$
since $2.8125U<4.75$. The right side minus the left is affine in
$R_0$ and convex in $w$, and is below $-.0003$ at all four corners.
For $R_0\ge.68$, $B\le1-R_0$ bounds the right side by
$.32U+.68V$, too small at both ends. This proves Eq.~\eqref{eq:excess}.

\subsection{Recovery at a specified source}\label{sec:local}
Above the boundary fix source $X$ and choose $XY$ with
$E_{XY}=u_X=u$. Evaluate $c,q,\Gamma_0,M,N$ at $u$.
For $u\le A_*/2$, $\nu_{XY}\ge n_*$ and $XY$ meets the more
accurate path edge. Both imaginary parts therefore dominate with
sign $h$ by Sec.~\ref{sec:dominant}. For $u>A_*/2$, the more accurate
path edge is $YZ$, with $E_{YZ}\le A_*-u$.
Thus $B_Y>R_Y$ in both cases.

Section~\ref{sec:oneedge} gives $D_X\ge G(u)$ for $u\le.10$.
For the remaining range suppose $D_X<G(u)$, which requires $u<A_*$.
Transpose the states at $X$ and absorb the optimal recovery
$\Lambda$ into the measurement. Since $\norm{\Delta_{Yi}}_1\le1$,
the change in visibility satisfies
\begin{equation}
 |\nu-\nu^\tau|\le\EE_i\norm{\Delta_{Xi}-\Lambda(\Delta_{Xi}\T)}_1
 \le\EE_i\sum_s d_{i,s}(\Lambda)=2D_X .
 \label{eq:S_quant_arc}
\end{equation}
Thus $\nu^\tau\ge c-2D_X>q$. Transposition conjugates just one
factor of the cubic moment,
\[
 \Gamma+\ii\Xi=-\gamma_X\gamma_Y,\qquad
 \Gamma^\tau+\ii\Xi^\tau=-\bar\gamma_X\gamma_Y .
\]
Both comparisons have the same deficit. Equation~\eqref{eq:pairtang} gives
\[
 \Gamma\ge\Gamma_0,\qquad
 0\le S=\Gamma^\tau+\Gamma_0+N(q-\nu^\tau)<\Gamma^\tau+\Gamma=-2\Real\gamma_X\Real\gamma_Y .
\]
The real parts must be nonzero and opposite. Put
$z=B_X/R_X$, $t=R_Y/B_Y$ and $P=R_XB_Y$. Then
\[
 (\Gamma,\Gamma^\tau)=P(z+t,t-z),\qquad
 (|\Xi|,|\Xi^\tau|)=P(|1-zt|,|1+zt|),\qquad z>-t,\quad S<2Pt .
\]
A bound transverse to the closing plane constrains $t$,
\begin{equation}
 |\Xi^\tau|\le mS+\eta j_0\sqrt S,\qquad
 1+zt<2mt+\sqrt{\sigma t(z+t)},\qquad
 (m,\eta,\sigma)=
 \begin{cases}
 (5,.8,.6),&.06\le u\le.11,\\
 (3,.5,.16),&.11\le u\le A_* .
 \end{cases}
 \label{eq:transverse}
\end{equation}
The second inequality uses $P\ge\Gamma_0/(z+t)$ and
$\sigma>2\eta^2j_0^2/\Gamma_0$, checked at the left endpoints.
For the first, use the Gram forms
of Sec.~\ref{sec:S3}. Denote their diagonal contractions by
$\mathcal G_\pm(H_\pm)$ and twice the signed imaginary cross term
by $\mathcal I(Z)$. With $f$ the coordinate of $Y_2\pm Y_3$,
the two transverse tables give
\[
 S=\mathcal G_+(H_+)+\mathcal G_-(H_-),\qquad
 \Xi^\tau=\mathcal I\big[Z+j_0(Ef\T+fF\T)\big],
\qquad
 \begin{pmatrix}mH_+&Z\\ Z\T&mH_-\end{pmatrix},
 \begin{pmatrix}H_+&E\\ E\T&a\end{pmatrix},
 \begin{pmatrix}H_-&F\\ F\T&b\end{pmatrix}\succeq0
\]
with $a+b=\eta^2/16$. Hence $|\mathcal I(Z)|\le mS$.
The remaining cross term is at most $4\sqrt{(a+b)S}$ by
Cauchy--Schwarz since $\mathcal G_+(ff\T)+\mathcal G_-(ff\T)=4(1-d)$.
In the rational parameter of Sec.~\ref{sec:S3}, the two tables
cover $[.096,.136]$ and $[.136,.225]$, giving the first bound
for $1/3\le\lambda\le1$ and the stronger one from the second
table for $1/2\le\lambda\le1$. The three compressed blocks have
Bernstein degree eight. Clearing denominators leaves trace
identities of degree at most 14. The programs check all 27
coefficient matrices per table and all trace coefficients at 15 integers.

For $u\ge.11$, Eq.~\eqref{eq:transverse} gives $t>.15$ since
$\sqrt{\sigma w}-w\le\sigma/4$ at $w=zt+t^2$.
When $z>0$ put $\ell=\sqrt{t/z}$. Dividing by $t$ and using
$z+1/t\ge2/\ell$ gives $2<2m\ell+\sqrt{\sigma(1+\ell^2)}$.
Hence $\ell>.11$ in the first range and $\ell>.25$ in the second.

\subt{Reducing the recovery bound to two variables}
For errors up to $s$, the planes give $\Gamma\ge\underline{\Gamma}(s)$,
with $\underline{\Gamma}(s)=1-4.089s$ for $s<.028$ and
$\underline{\Gamma}(s)=\Gamma_0(s)$ otherwise. On each interval
$u\in[L,E]$ choose a threshold $t_0$ for $t$.

For $u\le A_*/2$ take $t_0=1$ and use $XY$ directly, since $z>1$.
For $A_*/2<u\le.182$ set $a_0=\min(.137628,.275256-L)$.
The verification table checks $\underline{\Gamma}(E)>2Et_0$ and
$\underline{\Gamma}(a_0)t_0>2a_0$. When $t\le t_0$ the first forces $z>0$, as
otherwise $\Gamma\le Pt$ and $|\Xi|\ge P$ contradict $|\Xi|\le2E$.
When $t\ge t_0$ the real parts on $YZ$ are nonzero and opposite,
since otherwise $|\Xi_{YZ}|\ge t\Gamma_{YZ}>2a_0$.
In this case only the original comparison on $YZ$ is needed.
For $u\ge.182$ set $a_0=.275256-L$. Use the smaller of
$1/\underline{\Gamma}(a_0)-1$ and the upper bound on $t$ obtained by
inverting $\psi(t/(1+t))\ge6c(a_0)-5.0184$ in
Eq.~\eqref{eq:angular1}. A bound below $.15$ ends the argument.
Otherwise round it upwards to $t_0$, verify $\underline{\Gamma}(E)>2Et_0$ and
use $XY$.

On the selected edge label $Y$ as 2 and its neighbor as 1.
Then $\Gamma=R_1R_2+B_1B_2$. Let $v$ denote the fraction of
$\Gamma$ contributed by the real parts,
\[
 v=\frac{R_1R_2}{\Gamma},\qquad \zeta=2\sqrt{v(1-v)},\qquad
 W=(1-v)t+v/t,\qquad \frac{|\Xi|}{\Gamma}=|(1-v)t-v/t| .
\]
On $XY$ we have $\Gamma^\tau=(2v-1)\Gamma$,
$|\Xi^\tau|=W\Gamma$ and $v=\ell^2/(1+\ell^2)$.
Thus $.011<v<.264706$ for $u\le A_*/2$ by the product bound $.35$,
and $v>1/17$ above it. On $YZ$ take $0<v<1/2$.

Since $(1-v)t-v/t$ increases with $t$, its value
$C=(1-v)t_0-v/t_0$ gives $U=[-C]_+$ on $XY$ and $U=[C]_+$ on $YZ$.
Using $W^2=\zeta^2+(|\Xi|/\Gamma)^2$ gives
\[
 |\Xi|/\Gamma\ge U,\qquad W\ge W_0=\sqrt{\zeta^2+U^2}.
\]

Use $s=E$ on $XY$ and $s=a_0$ on $YZ$, $n=c(s)$, and the spectral
loss $\delta$ of Eq.~\eqref{eq:arcgram}. Every surviving interval
has $s\ge.028$. Necessary conditions now read
\begin{align}
 U\Gamma&\le2s,\quad \Gamma(1+W_0)\le(1-4\delta/9)^2,\quad
 \Gamma\ge\Gamma_0(s)+1.5d,\quad d\ge(8/9)\delta(1-3\delta/4),\nonumber\\
 (1-\theta U)\Gamma&\ge mn-a+\eta d,\qquad
 -(1-2v+\theta W_0)\Gamma\ge mq(L)-a+\eta d .
 \label{eq:arcboxes}
\end{align}
The second bound uses $\Gamma(1+W)=(B_1+R_1)(B_2+R_2)$.
In the last line use the upper four rows on the right of the
table in Sec.~\ref{sec:S3} for the direct comparison and the lower
four for the transposed one on $XY$. Apply Eq.~\eqref{eq:arcgram}
within its visibility range. For $s>.182$ the plane and diamond
bounds suffice.

The first range uses steps of $.002$ through $.137628$, the second
uses 79 intervals starting at $.137627$, and the third uses steps
of $.0005$ until $t>.15$ fails. The first two overlap at $A_*/2$.
For each box in $(v,\Gamma)$, bound $\zeta$ from below at the
endpoints and use the one-sided bounds on $U,W_0$ above, reverting
to $\zeta$ if $U$ might vanish. Intersect the resulting bounds on
$\Gamma$ in Eq.~\eqref{eq:arcboxes}. For $s\le.182$,
$n^2\le\min(1-\max\delta_i,1-\delta+3\delta^2/4)$ implies
$\delta<.30$. Starting at $\delta_+=.30$, use
\[
 (1-4\delta/9)^2\le1-(8/9-16\delta_+/81)\delta,\quad
 d\ge(8/9)(1-3\delta_+/4)\delta
\]
to tighten $\delta_+$ three times. In Eq.~\eqref{eq:arcgram},
$V=\Gamma$ and the left side decreases with $\Gamma$ and $\delta$.
Use their upper bounds on the left and a lower bound on
$\zeta\Gamma$ on the right, replacing any negative coefficient of
$\delta$ there by zero. Bisect surviving boxes along the longer
side. Integer division and square roots round bounds outwards
in units of $10^{-6}$. The three searches exclude all boxes in
$835$, $25476$ and $2773$ nodes. A second check eliminates
$\Gamma$ between the affine bounds before subdividing $v$.

Returning to the original source labels and using $u_j\le A-u_2$
gives
\begin{equation}
 D_j^\infty\ge D_j\ge G(u_j)\ge G(A-u_2)\ge G(A)+\tfrac23u_2.
 \label{eq:recoveryarc}
\end{equation}
The last step is strict for $u_2>0$ by Eq.~\eqref{eq:readellipse}.

\subsection{Attainment and the jump}\label{sec:attain}
At and below the boundary, Sec.~\ref{sec:S2} realizes $(A,r)$
with real states. The identity channel and Eq.~\eqref{eq:S_fidelity_cost}
give $\HH=\TT=\TT_\infty=0$.

Above the boundary, Eq.~\eqref{eq:excess} gives shared handedness
for $A<A_*$ or $u_2>0$. For $A=A_*$ and $u_2=0$, use the perfect
edge and the closing edge as a path of error $z=1-r<A_*$.
Its closing score is $1-A_*=R(A_*)>R(z)$. The perfect edge still
fixes $h$, so Eq.~\eqref{eq:excess} gives $H_j(h)\ge G(z)>0$ everywhere.

\subt{Recovery with a classical flag}
Fix all three edge errors and a source $j$. At $u=u_j$ write
$c=\cos\phi$, $q=\cos(\theta-\phi)$ with $\cos\theta=1/3$ and
$0\le\phi\le\theta/2$ as in Eq.~\eqref{eq:arcpar}. Source $j$ samples
a flag $w$ uniformly from the four even sign triples, one per body
diagonal of the cube. On input $(k,s)$ it sends $w$ and a qubit
with Bloch vector $sU_w\mathbf e_k$, where
\begin{equation}
 O_w=I-\tfrac23ww\T,\qquad
 L_w=\frac{3O_w-I}{\sqrt8},\qquad U_w=cI+\sin\phi\,L_w .
 \label{eq:S_cube}
\end{equation}
The reflection $O_w$ moves each axis through $\theta$, with
$L_w\mathbf e_k$ the unit tangent toward the reflected axis.
For each $w$ the two signs give antipodal states, so their
average hides the axis even when the flag is available.

The other sources send ideal Pauli states. Since $\EE_w ww\T=I$,
$\EE_w L_w=0$ and $\EE_w U_w=cI$. Ignoring the flag gives
visibility $c$ on both incident edges and unity on the opposite
edge. Retain the Bell measurement outcome with probability
$\nu_e/c$ on either incident edge and $\nu_e$ on the opposite
edge. Otherwise report an odd sign triple chosen uniformly at
random. These probabilities lie in $[0,1]$ by definition of $u_j$.

On the transposed input the rotation $O_w\operatorname{diag}(1,-1,1)$
implements the desired reflection. Since $O_w^2=I$,
\[
 O_wU_w=qI+\sin(\theta-\phi)L_w .
\]
Retain the flag with probability $\sin\phi/\sin(\theta-\phi)$
and otherwise redraw it uniformly. Given output flag $w$ the
recovered Bloch vector is $s(qI+\sin\phi\,L_w)\mathbf e_k$.
The flag stays uniform and only the axial component changes,
giving trace distance $(c-q)/2=G(u_j)$ on every input.

\subt{Optimizing the error split}
Equation~\eqref{eq:recoveryarc} and the construction give
$\inf D_j=\inf D_j^\infty=G(u_j)$ separately at each source.
Both ends of an edge of minimum error have that error as $u_j$.
At the third source $u_j$ is the median. Thus
$u_*=\max_j u_j=\med(E_{12},E_{23},1-r)$ and the common cost
$G(u_*)$ is attained at a source with $u_j=u_*$.

At fixed $(A,r)$, an equal split maximizes $u_2$ at $A/2$.
Placing the entire path error at a given outer source maximizes
its incident minimum at $\min\{A,1-r\}$. Since $G$ decreases,
this proves Eq.~(14) and gives
\[
 \max_{0\le u_2\le A/2}u_*=\max\{A/2,\min\{A,1-r\}\}
 =\med(A/2,A,1-r)=\hat u,\qquad
 \TT=\TT_\infty=G(\hat u).
\]
At $A_*$ the middle source retains a jump of
$G(A_*/2)=(2\sqrt6-3)/18$.

On the plateau $\hat u=A$. Equations~\eqref{eq:S_fidelity_cost}
and \eqref{eq:excess} give $G(A)\le\HH\le\TT=G(A)$.
The strict bounds in Eqs.~\eqref{eq:excess} and
\eqref{eq:recoveryarc} force $u_2=0$ at any of the three minima.
By Lemma~2 the perfect edge joins two Pauli sources, each of
cost $1/3$. At a minimum of the mean cost the third has cost $G(A)$.

\subt{Smooth probabilities and discontinuous certification}
Averaging over the flag gives the conditional distribution
\begin{equation}
 P(t\mid e,k,s,k',s')=\tfrac14(1+\nu_e\delta_{kk'}ss't_k).
 \label{eq:S_continuous_table}
\end{equation}
Fix three ideal Pauli sources and use
$M_e(t)=\nu_e B_t+(1-\nu_e)I/4$, where $B_t$ are the Bell projectors.
For $(\nu_{12},\nu_{23},\nu_{31})=(1,1-2A/3,(1+2r)/3)$ this gives
the same distribution. At fixed $A$ only the measurement on $31$
varies with $r$. Every probability is affine in $r$ and each $D_j=1/3$.

At $r=R(A)$ the real strategy in Sec.~\ref{sec:S2} reproduces
all these probabilities with $D_j=0$ at every source.
For $A<A_*$ the plateau fixes the right limit of all three
guarantees at $G(A)$. At $A=A_*$,
$0\le\HH\le\TT=\TT_\infty=G(\hat u)\to0$ as $r\downarrow R(A_*)$.
Thus the jump is $G(A)=b$ throughout the arc.
Equation~\eqref{eq:S_ellipse_id} gives Eq.~(13).

\subt{Certification from the full distribution with one perfect edge}
Fix $E_{12}=0$, $E_{23}=A$ in Eq.~\eqref{eq:S_continuous_table}.
At and below the arc the real strategy in Sec.~\ref{sec:S2} has
zero cost. On the commuting branch the effects on $12$ are sums
of product projections on $\supp(\omega_1\otimes\omega_2)$,
so partial transposition gives $r\le R(A)$. For $r>R(A)$,
Lemma~2 therefore fixes Pauli frames of the same handedness $h$
at sources 1 and 2. Both have $H_j(h)=D_j=D_j^\infty=1/3$
by Secs.~\ref{sec:readouts} and \ref{sec:decoder}.

At source 3 put $u=\min\{A,1-r\}$. Transferring the ideal frame
on the edge of error $u$ gives $x\ge\max\{\nu_{23},\nu_{31}\}=c(u)$,
since $\sqrt{\omega_l}L_i\sqrt{\omega_l}=\Delta_{li}$ at an ideal
neighbor. Equation~\eqref{eq:readellipse} gives $y\le q(u)$, hence
$D_3^\infty\ge D_3\ge H_3(h)\ge G(u)$. The flag construction at
source 3 realizes the full distribution and attains all three
bounds. With this fixed split, both ends of the perfect edge retain
the full jump even at $A=A_*$.

\section{Finite data and imperfect preparations}\label{sec:S5}

\subt{The counting test}
If $p_{12},p_{23}\le1/40$, then $A\le3/20$ and both path
visibilities are at least $.95$. For $r>R(A)$ the edges select
the same sign by Sec.~\ref{sec:S3}. Since $u_j\le3/40$,
Sec.~\ref{sec:oneedge} gives $D_j\ge H_j(h)\ge G(3/40)>1/6$.

On each path trial, a mismatch on $12$, a mismatch on $23$,
and no mismatch occur with probabilities $p_{12}/2$, $p_{23}/2$,
and $1-A/6$, respectively. The totals
\[
 X=X_1+X_2\sim\mathrm{Bin}(3000,A/6),\qquad
 Y\sim\mathrm{Bin}(1800,p_{31})
\]
are independent. If either path probability exceeds $1/40$, its
count alone bounds acceptance by
$\Pr[\mathrm{Bin}(3000,1/80)\le25]<.0195$.

Otherwise the null region has $p_{31}\ge[1-R(A)]/3$.
Acceptance requires $X\le50$ and $3X+Y\le416$. The event decreases
in both counts. On each interval $A/6\in[a,b]$, monotonicity of
$R$ gives
\[
 \Pr(\mathrm{pass})\le\sum_{x=0}^{50}\Pr(X'=x)\Pr(Y'\le416-3x),
 \quad X'\sim\mathrm{Bin}(3000,a),\quad
 Y'\sim\mathrm{Bin}\big(1800,[1-R(6b)]/3\big).
\]
Take $(a,b)=(i,i+1)/50000$ for $0\le i<1250$. With $m=6(i+1)$
round the closing parameter down to
$[150000+m-\lceil\sqrt{8m(150000-m)}\rceil]/450000$.
The sums then have common denominator $50000^{3000}450000^{1800}$.
The largest bound occurs on $[.01464,.01466]$ and lies between
$.03262539538$ and $.03262539539$. This proves the stated
$3.263\%$ bound.

At $p_{12}=p_{23}=.01$ and $r=.53$ we have $p_{31}=47/300$
and $X_1\mid X=x\sim\mathrm{Bin}(x,1/2)$. Restoring both path
cutoffs gives the power
\[
 \Pr(\mathrm{pass})=\sum_{x=0}^{50}
 \Pr(X=x)\Pr(Y\le416-3x)\Pr\{x-25\le\mathrm{Bin}(x,1/2)\le25\}
 \simeq96.5796\%.
\]

\subt{Imperfect preparations}
To prove Eq.~(20) we compare the measured pairs with independent
preparations satisfying axis hiding and bound their spectral
deficits (Sec.~\ref{sec:readouts}). We use two supporting planes,
\begin{equation}
 \Gamma_{jl}\ge6\nu_{jl}-5.004+1.45d_{jl},\qquad
 \Gamma_{jl}\ge2.4\nu_{jl}-2.164 .
 \label{eq:S_planes}
\end{equation}

In the Gram form of Sec.~\ref{sec:readouts} take the first 11 words for the
first plane and all 12 for the second,
\[
 W=(42,53,6,71,17,24,35,143,152,262,273,241),\qquad V^\pm=W\pm W^{(23)}.
\]
For the integer matrices $H^\pm$ in \path{validation/sos_certificates.json},
average over the six axis permutations and four even sign changes
of $G_k,Y_k$. In the notation of Eq.~\eqref{eq:fixedplanes},
\begin{equation}
 \Gamma_{jl}+a-m\nu_{jl}-\eta d_{jl}
 =\frac1{N_0}\EE
 \sum_{\epsilon=\pm}\sum_{u,v} H^\epsilon_{uv}
 \tr\!\left[(V^\epsilon_u)^\dagger(X+Y_1)V^\epsilon_v\right]\ge0 .
 \label{eq:S_sos}
\end{equation}
Here $(m,a,\eta,N_0)$ equals $(6,5.004,1.45,2\times10^6)$ or
$(2.4,2.164,0,10^6)$. Applying the first plane on the path and
the second on the closing edge gives
\begin{equation}
 \sum_e\Gamma_e-1\ge
 \tfrac85\big(r-\tfrac52 A-\tfrac{93}{400}\big)+1.45(d_{12}+d_{23}).
 \label{eq:S_sum}
\end{equation}

Write $\rho_j(k,s)=\sigma_{jk}+s\Delta_{jk}$ for the actual
marginals. The axis and hidden sign are uniform. The observer can
access the entire emitted system, including any flag. By duality,
$3P_{\mathrm{guess}}(k\mid j)=\min\{\tr Z:Z\succeq\sigma_{jk}\ \forall k\}$.
Increasing $Z$ to trace $\kappa$ gives
$\kappa\omega_j\succeq\sigma_{jk}\succeq\pm\Delta_{jk}$.
Thus $\widetilde\rho_j(k,s)=\omega_j+s\Delta_{jk}/\kappa$ hides the axis.
Replacing each pair by the product of its marginals changes the
mismatch probability by at most $\delta$. Rescaling the two sign
differences then gives, with $\xi=\kappa^2-1$,
\[
 \widetilde\nu_e\ge\frac{\nu_e-2\delta}{\kappa^2},\qquad
 \widetilde E_e\le U(E_e),\qquad
 U(u)=\frac{u+3\delta+\tfrac32\xi}{\kappa^2}.
\]
Thus $\widetilde u_j\le U(u_j)$ and $\widetilde u_*\le U(u_*)$.
The same rescaling forces a spectral deficit. Put
$L=\omega_j^{-1/2}\sigma_{jk}\omega_j^{-1/2}/\kappa\preceq I$.
Since $-L\preceq\widetilde K_{jk}\preceq L$, we have
$\widetilde K_{jk}=\sqrt L H\sqrt L$ for a Hermitian contraction $H$.
Thus $\widetilde K_{jk}^2\preceq L$,
$\widetilde\mu_{jk}\le\tr(\omega_j L)=1/\kappa$ and
$\widetilde d_{jl}\ge1-\kappa^{-2}$. Equation~\eqref{eq:S_sum}
now yields
\[
 \sum_e\widetilde\Gamma_e-1\ge\frac8{5\kappa^2}
 \big(r-\tfrac52 A-\tfrac{93}{400}-18\delta-6.42\xi\big)>0 .
\]

The two auxiliary edges with the smallest errors satisfy
$\widetilde E_e\le U(u_*)<.078$. Their visibilities exceed
$(1+\sqrt{2/3})/2$, so the same component dominates at all three
sources by Sec.~\ref{sec:dominant}. Dominant real parts would
alternate in sign along these edges. Label their shared vertex 2 and put
$b_j=|\Real\widetilde\gamma_j|$. The diamond and
Eq.~\eqref{eq:S_planes} give $b_j\ge\widetilde\Gamma_{jl}>1/2$
on both edges. Hence
\[
 \sum_e\widetilde\Gamma_e
 \le b_2(b_1+b_3)-b_1b_3+\sum_{jl}(1-b_j)(1-b_l)
 =1+2(1-b_2)(1-b_1-b_3)\le1 ,
\]
a contradiction. The imaginary parts therefore share a dominant
sign $h$. Since $\widetilde u_j<.10$, Sec.~\ref{sec:oneedge} gives
$\widetilde H_j(h)\ge G(\widetilde u_j)$.

For each decoder the excess fidelity over $1/2$ is linear in the
sign differences, so $H_j(h)=\kappa\widetilde H_j(h)$.
The first bound in Eq.~\eqref{eq:S_fidelity_cost} holds for any
six states. With $G((5-\sqrt{22})/4)=1/6$ we obtain
\[
 D_j\ge H_j(h)\ge\kappa G(U(u_j))\ge\kappa/6 .
\]
At the operating point in the Letter, $\kappa=1.01$ and
$\delta=.0005$ give a margin of $.009458$ in the second inequality
of Eq.~(20). Here $U(u_j)=U(.03)=1233/20402$ for every $j$,
so $\kappa G(U(u_j))>.1893$.

\bibliography{references}